\documentclass[preprints,commentary,accept,moreauthors,pdftex]{Definitions/mdpi} 

\def\AEF{Faraggi, A.E.}

\def\IJMP#1#2#3{{\it Int.\ J.\ Mod.\ Phys.}\/ {\bf A#1} (#2) #3}

\def\EJP#1#2#3{{\it Eur.\ Phys.\ J.}\/ {\bf C#1} (#2) #3}
\def\EJST#1#2#3{{\it Eur.\ Phys.\ J.}\/ {\bf ST#1} (#2) #3}
\def\APP#1#2#3{{\it Astropart.\ Phys.}\/ {\bf #1} (#2) #3}
\def\JHEP#1#2#3{{\it JHEP}\/ {\bf #1} (#2) #3}
\def\NPB#1#2#3{{\it Nucl.\ Phys.}\/ {\bf B#1} (#2) #3}
\def\PLB#1#2#3{{\it Phys.\ Lett.}\/ {\bf B#1} (#2) #3}
\def\PRD#1#2#3{{\it Phys.\ Rev.}\/ {\bf D#1} (#2) #3}
\def\PRL#1#2#3{{\it Phys.\ Rev.\ Lett.}\/ {\bf #1} (#2) #3}
\def\PRT#1#2#3{{\it Phys.\ Rep.}\/ {\bf#1} (#2) #3}
\def\etal{{\it et al\/}}

\newcommand{\kl}{\kappa_\lambda}
\newcommand{\kV}{\kappa_V}
\newcommand{\abinv}{\,\mathrm{ab}^{-1}}
\newcommand{\ee}{e^+e^-}

\def\beq{\begin{equation}}
\def\eeq{\end{equation}}
\def\beqn{\begin{eqnarray}}
\def\eeqn{\end{eqnarray}}

\def\nbsn{${\rm Nb}_3{\rm Sn}$}
\def\nbti{NbTi}

\definecolor{gris}{rgb}{.85,.85,.85}
\definecolor{grise}{rgb}{.45,.45,.45}
\definecolor{bluemar}{rgb}{0,0,.7}
\definecolor{greenmar}{rgb}{0,.7,0}
\definecolor{redmar}{rgb}{.9,0,0}
\definecolor{brown}{rgb}{1,.5,0}
\definecolor{bluesoft}{rgb}{.9,1,1}
\definecolor{yellowmar}{cmyk}{0,0,.1,0}
\definecolor{magentamar}{rgb}{.5,0,.5}
\newcommand{\bl}{\color{bluemar}}
\newcommand{\rd}{\color{redmar}}

\newcommand{\gr}{\color{greenmar}}
\newcommand{\ma}{\color{magentamar}}
\newcommand{\bk}{\color{black}}

\firstpage{1} 
\pubvolume{1}
\issuenum{1}
\articlenumber{0}
\pubyear{2021}
\copyrightyear{2020}
\datereceived{} 
\dateaccepted{} 
\datepublished{} 
\hreflink{https://doi.org/} 
\pdfoutput=1

\Title{Standard Model and Beyond with Strings Attached}

\TitleCitation{Standard Model and Beyond with String Attached}

\Author{Alon E. Faraggi $^{1}$,*\orcidA{0000-0001-7123-6414}}

\AuthorNames{Alon Faraggi}

\AuthorCitation{Faraggi, A.E.}

\address{%
$^{1}$ \quad Department of Mathematical Sciences, University of Liverpool, Liverpool L69 7ZL, United Kingdom}

\corres{alon.faraggi@liv.ac.uk}

\abstract{ The Standard Model agrees with all sub--atomic
  observational data to date, but leaves several unresolved
  problems. Among them the flavour problem,
  the strong CP problem, the hierarchy
  problem, dark matter and dark energy.
  To address them, one may construct models
  Beyond the Standard Model that utilise
  the framework of point particle
  quantum theories. String theory is an extension of point particle
  quantum theories that provides a self--consistent framework for the
  synthesis of the Standard Model with gravity. The consistency
  constraints imply the existence of the gauge and matter structures
  observed in the Standard Model and the existence of Beyond the Standard
  Model sectors that may address some of its shortcomings. The construction
  of string models that reproduce the core structure of the Standard Model
  and their Beyond the Standard Model signatures are discussed. It is argued
  that the highest priority of forthcoming particle physics experiments
  is the measurement of the triple Higgs coupling.
  A comparative analysis of the measurement of the triple Higgs coupling
  at a leptonic FCC@350GeV versus an hadronic FCC@50TeV is illustrated.  
}


\begin{document}

\section{Introduction}

\begin{figure}[h]
  \begin{minipage}[t]{20pc}
    \vspace{0pt}
    \includegraphics[width=\linewidth]{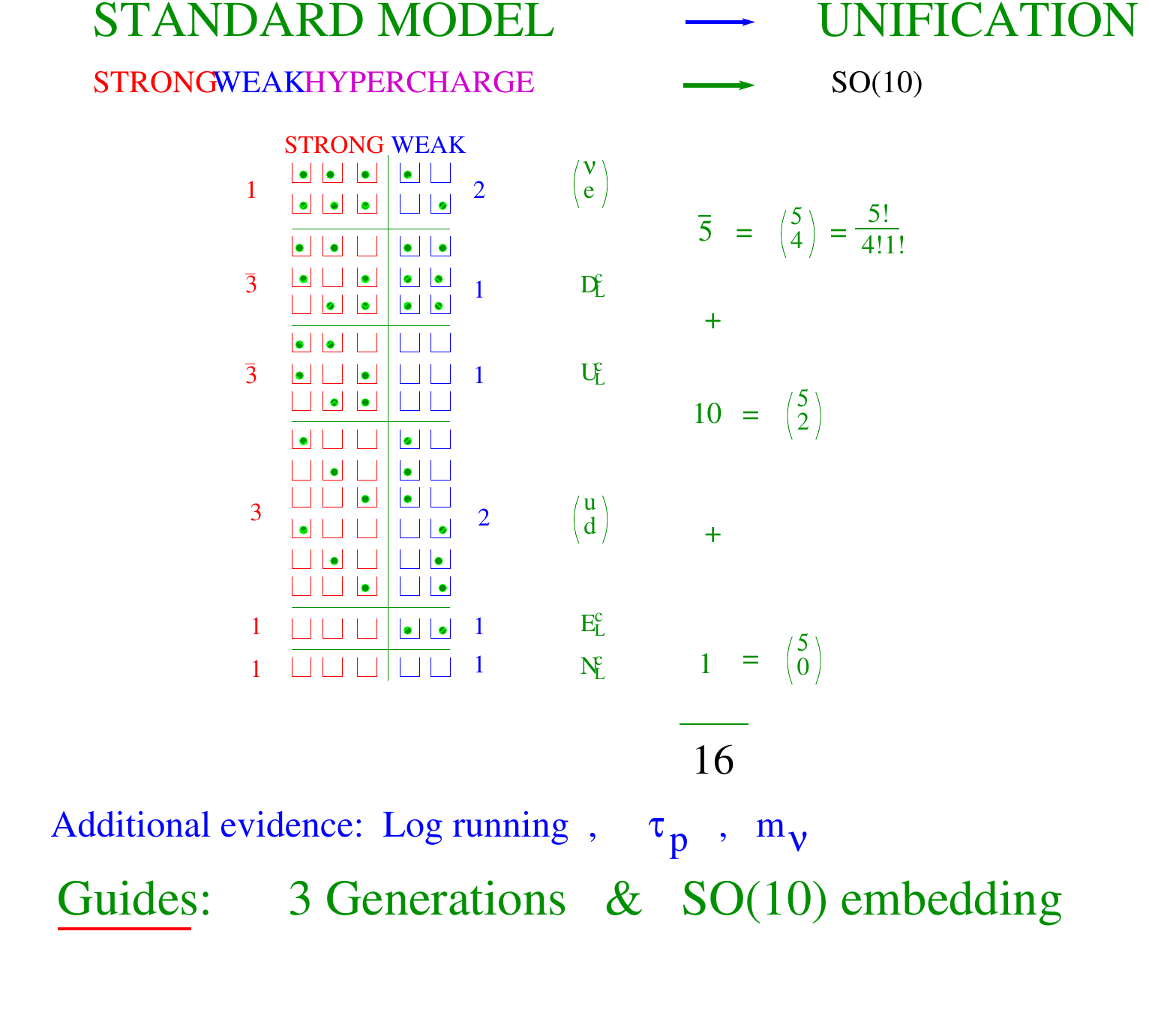}
  \end{minipage}\hspace{2pc}%
\begin{minipage}[t]{10pc}
\caption{\label{figure1}%
\emph{
In $SO(10)$ GUT each SM generation
is embedded in a single spinorial $16$ representation.
Proton lifetime, suppression of left--handed neutrino masses and
logarithmic running of the SM parameters provide further 
evidence for high--scale unification.
}
}
\end{minipage}
\end{figure}

The Standard Model of particle physics provides viable
parameterisation of all subatomic 
observable data. The experimental discovery of the Higgs
resonance at the LHC indicates that the Electroweak symmetry
breaking mechanics is a perturbative rather than non--perturbative. 
This observation solidifies the hypothesis that the Standard Model
continues to 
provide viable perturbative parameterisation up the GUT and possibly the
Planck scale. 
Furthermore, the multiplet structure of the Standard Model,
the longevity of the 
proton lifetime and the suppression of left--handed neutrino masses
support the realisation of $SO(10)$ Grand Unification Theoretical
structures in nature. The multiplet structure of
a Standard Model generation and its embedding in $SO(10)$ spinorial
representations is depicted in figure \ref{figure1}. 

The spinorial
16 representation can be expressed as taking five empty caps and
placing, even or odd, number of coins in the cups,
with at most one coin in each cup, and counting the number of
possibilities. Placing, 0 coins gives 1 possibility, 2 coins
gives 10 possibilities, and 4 coins exactly 5 possibilities.
We get the same if we place odd number of coins, {\it i.e.},
5 coins gives 1 possibility, 3 coins 10 possibilities,
and 1 coin gives 5 possibilities.
The profound fact
is that this ``toddler's exercise'' fits the spectrum of
one Standard Model generation
(including a right--handed neutrino).
We should note that this
is not mandatory. Even if we accept the gauge principle as
underlying all fundamental non--gravitational interactions,
We  could have tried to fit the experimental
sub--atomic data with an infinite array of
gauge groups and representations.
Embedding the Standard Model families in spinorial $SO(10)$
multiplets correlates 54 experimental data points,
being the gauge charges
of the three Standard Model generations, each containing
six states under three group factors, into one, which is the number
of spinorial multiplets required to accommodate the Standard Model
generations. 
We may choose to view this remarkable
coincidence as indicating an underlying basic property in
nature, or as a mere phantom of our primitive experimental
reach.

Appealing as they are, Grand Unified Theories cannot be the end of the
road. They do not explain many of the features of the Standard Model.
The gauge symmetries are constructed to fit the data and do not follow
from a fundamental principle. Similarly, the replication of the families
and the values of the favour parameters are not explained. The origin
of electroweak symmetry breaking and its separation from the GUT and
Planck scales are not understood. Most
importantly, gravity is not accounted for in the Standard Model.
Furthermore, the synthesis of the Standard Model and gravity
results in observational and conceptual problems, {\it i.e.}
dark matter, dark energy, the existence of singularities, {\it etc}.
It is evident that the resolution of these questions should be sought
by unifying the Standard Model with gravity. 
String theory provides a self--consistent framework for the synthesis
of the Standard Model with gravity. Well motivated hypotheses 
given the Standard Model data, are the existence of three chiral
generations in nature and their $SO(10)$ embedding.


\section{What is string theory?  }

The question is often asked {\it ``What is string theory?''}
\cite{Polchinski1994}. The answer to this question is an
area of active research exploration. I will give here my
current take on it. In quantum field theories particles are
idealised as point particles and their propagation along the
worldline. There is, however, nothing fundamental about the
idealisation of particles as point particles.
String theory is a mundane extension of the concept of a
point quantum particle in which the propagation of the particle
contains in addition to its worldline an internal parameter.
The propagation of a string particle then extends a worldsheet
rather than a worldline. We can view the point particle and the
string particle as merely the first two terms in a more extensive
perturbative expansion, and imagine that
higher order terms in the expansion
include more internal parameters and possibly more time--like
parameters. 
\begin{figure}[h]
    \centering
 \includegraphics[width=18pc]{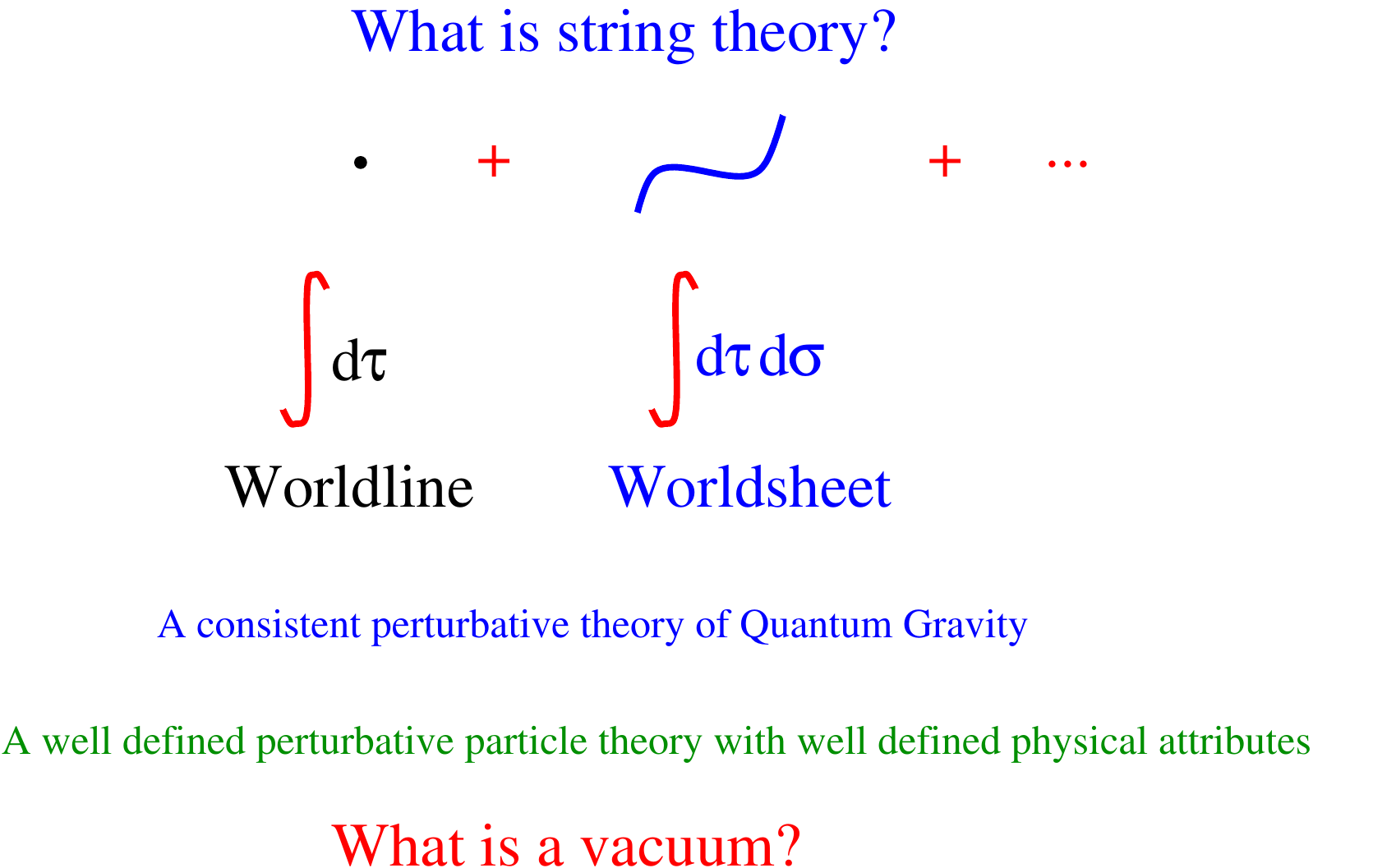}
\caption{\label{figure2}%
\emph{
A well defined perturbative quantum
particle theory with well defined physical attributes.
}
}
\end{figure}
We learn that point particle quantum field theories
do not provide a consistent synthesis of quantum mechanics
with gravity, whereas string theory does provide such a consistent
framework, and higher order brane theories may be necessary for a
non--perturbative formulation of string theory. Fundamentally, however,
both point particle theories and string theories provide
a well defined perturbative particle theory with well defined
physical attributes, which include their properties under the spacetime
Poincare group as well as their charges under some internal group.
This enables us to construct models in both approaches with
definite spacetime and internal attributes. 
In both frameworks, the particle properties are obtained by acting on
the vacuum with quantised creation operators. The fundamental question
therefore might be not {\it ``What is string theory?''} but rather
{\it What is a vacuum?}. This logic is summarised in figure \ref{figure2}.

\begin{figure}[h]
    \centering
 \includegraphics[width=18pc]{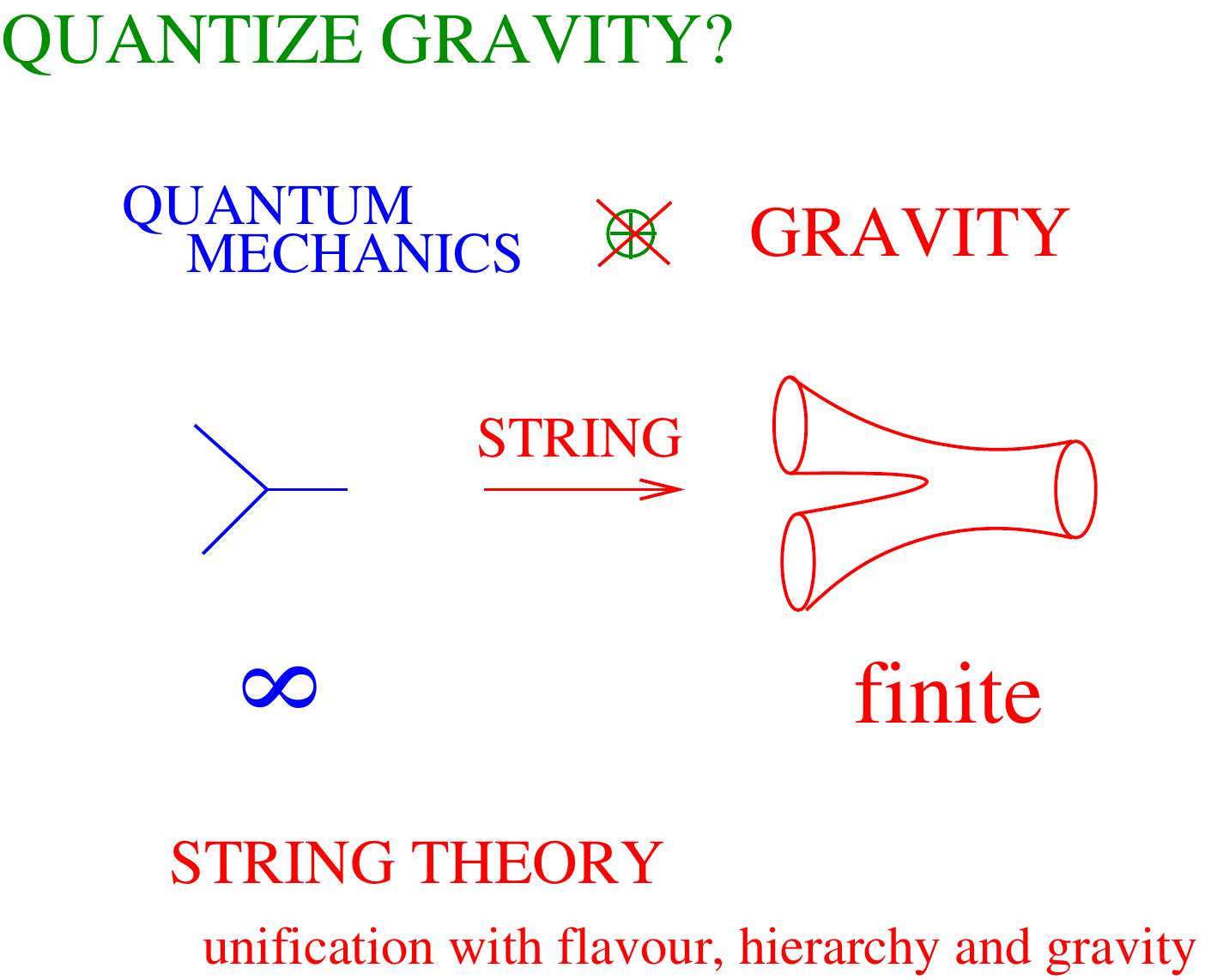}
\caption{\label{figure3}%
\emph{
In quantum field theories particles interact at a point which leads to
infinites when we combine them with gravity. String theory yields a finite
theory by extending the point particle interpretation of elementary particles
to string particles. 
}
}
\end{figure}

The view of
particles as idealised points is of course naive because in quantum
theories
particles are fields that exist everywhere. It is perhaps more sensible
to refer to particles as idealised points when we consider their
interactions, as depicted in figure \ref{figure3}. Point particle
quantum field theories lead to infinities that can be absorbed into a
finite
number of experimentally measured parameters. Quantum field theories
of gravity contain infinite number of infinities and are not
renormalisable.
By smoothing out the interactions, string theory produces a
finite theory
of quantum gravity. 

String theory \cite{stringtheory} is one approach to quantum gravity. 
There are of course many others, among them {\it e.g.} loop--quantum
gravity \cite{loopy} and non--commutative geometry \cite{noncommutative}. 
The main merit of string theory is that its consistency conditions mandate
the existence of the gauge and matter states that are the building blocks
of the Standard Model. String theory is therefore relevant for the
observational data encoded in the Standard Model. For this purpose
it is possible to construct string models that recapture the core
structure of the Standard Model and calculate its observational
parameters from an underlying theory of quantum gravity.
Phenomenological three generation string models are constructed
for this purpose. It is often stated that string theory gives rise
to $10^{500}$ vacua and therefore it lacks predictive power. This is
a vacuous statement. By this criterion, quantum field theories are
not predictive either since there is no principle that dictates the
choice of the gauge symmetries and matter representations.
String theory is as predictive as quantum field theories.
In a given string vacuum the gauge symmetries and matter states
are fixed and we can in principle calculate the low scale observables.
Whether there exist a vacuum selection mechanism in string theory
is a question of ongoing and future research.
At present the best we can do is study the characteristics of
different classes of string compactifications and extract
their general phenomenological properties. 
One of the generic properties of all the quasi--realistic
string vacua studied to date is the fact that the Higgs boson
arise as fundamental scalar state in the string spectrum, and
leads to potentially viable fermion mass matrices.
Thus, if future experimental data will indicate that the Higgs boson
is a composite rather than fundamental particle, it will nullify
the validity of all these string vacua \cite{DFGG, ForC}.
A particular class of phenomenological string vacua are the
heterotic--string models in the free fermionic formulation
\cite{fff} that correspond to $Z_2\times Z_2$ orbifolds
of six dimensional toroidal lattices at special points in the
moduli space.
The fermionic $Z_2\times Z_2$ orbifolds provide a fertile arena
to construct large number of three generation models with some
unbroken $SO(10)$ subgroup and the required Higgs spectrum to reduce
the symmetry to that of the Standard Model and produce viable
mass spectrum. 

\section{Fermionic $Z_2\times Z_2$ orbifolds}

The fermionic $Z_2\times Z_2$ orbifolds produce benchmark models
to study how the detailed phenomenology of the
Standard Model and unification can be extracted from
string theory \cite{FR1}.
Among there are:
\begin{itemize}
\item
  The first Minimal Standard Heterotic--String Models
  (MSHSM) in which only the states of the Minimal Supersymmetric
  Standard Model (MSSM) remain in the effective low energy field theory
  below the string scale \cite{fny, mshsm};
\item
  Top quark mass prediction at $\sim 175-180$GeV \cite{tqmp},
  several years prior to its experimental observation
  \cite{topdiscovery};
\item
  Analysis of cubic level and higher order terms in the
  superpotential leading to qualitatively viable fermion
  masses and mixing matrices \cite{CKM};
\item
  Implementation of a seesaw mechanism in string theory
  yielding suppression of left--handed neutrino masses \cite{nmasses};
\item
  Thorough analysis of gauge coupling unification in free
  fermionic models, suggesting that heterotic--string
  scale unification necessitates the existence of potentially stable
  intermediate matter thresholds \cite{gcu};
\item
  Demonstration of proton stability in some string models \cite{ps}.
The Essential role of string derived symmetries in ensuring proton stability and light neutrino masses \cite{patiproton};
\item
  Supersymmetry breaking by the Scherck--Schwarz and the
  decompactification problem \cite{sd}; 
\item
  Existence of quasi--realistic string vacua in which all the
  untwisted toroidal moduli are projected out from
  the massless spectrum \cite{moduli};
\item
  A detailed classification program of fermionic $Z_2\times Z_2$
  heterotic--string
orbifolds was developed since 2003
\cite{SO10classi, classi, asyclass}, building on earlier
classification of type II strings \cite{typeIIclassi}.
The classification program led to numerous results. Among them 
the discovery of Spinor--Vector Duality (SVD) \cite{svd}
and string derived $Z^\prime$ models \cite{sdzprime}.
In recent years, the classification program was extended to
string vacua with asymmetric boundary conditions \cite{asyclass};
\item
  Non--supersymmetric string vacua and vacuum stability
  \cite{nonsusy}.
A central issue in string phenomenology is
supersymmetry breaking.
Its breaking induces vacuum instability
in the form of physical
tachyonic modes, and run away vacuum configurations.
The question of vacuum stability is tied with the problem
of moduli stabilisation and the construction of
asymmetric string vacua in which the moduli are fixed at the
self dual point. 
Whether there exists a stable string vacuum
with broken supersymmetry is likely to remain an area
of active inquiry in the coming years.
\end{itemize}
%
The quasi--realistic free fermionic models provide the
arena to calculate the parameters of the Standard Model
from a fundamental theory of quantum gravity. A robust
prediction of these models, and more generally of all 
perturbative string models, is that the Higgs boson
is a fundamental scalar state in the spectrum
of the string models. Observation of a composite
Higgs structure will nullify all perturbative
string vacua. Whether or not a composite Higgs boson
model can be compatible with string theory remains
to be seen. In addition for providing the framework
for Standard Model phenomenology, the free fermionic
constructions give rise to various scenarios for
physics beyond the Standard Model. Some of these will be
discussed in section \ref{bsmsp}.

\section{Construction of fermionic $Z_2\times Z_2$ orbifolds}
\label{cfz2z2o}

In this section I briefly recap the general structure of the
fermionic $Z_2\times Z_2$ orbifolds.
In the free fermionic construction the
degrees of freedom needed to define a consistent string vacuum
are worldsheet Majorana--Weyl free fermions. 
The constructions are mathematically
equivalent to bosonic compactifications on six dimensional tori
\cite{panos}.
In four dimensions in the light--cone gauge,
there are twenty left--moving and forty--four
right--moving real two dimensional 
worldsheet fermions. Eight
left--moving real fermions correspond to the
Ramond--Neveu--Schwarz fermions of the ten dimensional superstring,
whereas twelve worldsheet real fermions correspond to 
the six left--moving compactified coordinates, and 
twelve right--moving real fermions correspond to 
the six right--moving compactified coordinates.
Thirty--two additional right--moving real
fermions are combined into sixteen complex fermions that
produce the rank sixteen gauge symmetry of the 
ten dimensional heterotic--string.
Five of the sixteen right--moving complex, 
${\bar\psi}^{1,\cdots,5}$, give rise the $SO(10)$ GUT symmetry
that produces the gauge symmetries of the Standard Model.
Eight complex right--moving fermions,  
${\bar\phi}^{1,\cdots,8}$ produce the
hidden sector gauge symmetry; ${\bar\eta}^{1,2,3}$ 
give rise to three $U(1)$ observable gauge symmetries;
$\{y,\omega\vert{\bar y},{\bar\omega}\}^{1,\cdots,6}$
correspond to the internal six compactified dimensions; 
String models in the free fermionic construction are defined
in terms of a set of boundary condition basis vectors, 
which denote the phases of the fermions around the noncontractible
loops of the vacuum to vacuum amplitude, and the Generalised GSO (GGSO)
projection coefficients of the one--loop partition function \cite{fff}.
The structure of the construction is depicted schematically below.


\noindent
\leftline{
{\rd \underline{\hbox{{\bl Fermionic Construction}}}}}
\vspace{4mm}
\leftline{\bl{~~~${\underline{{\hbox{Left-Movers}}}}$:%
~~~~$\psi^{\mu}~,~~~~\gr{ \chi_i},~~~~\rd{ y_i,~~%
\omega_i}$~~~~$({\mu=1,2},~  i=1,\cdots,6)$}}
\vspace{4mm}
\bl{\leftline{~~~${\underline{{\hbox{Right-Movers}}}}$}}%
$${\bar\phi}_{A=1,\cdots,44}=
\begin{cases}
~~\rd{ {\bar y}_i~,~ {\bar\omega}_i} & ~~~i=1,{\cdots},6\cr%
  & $ $\cr%
~~\gr{ {\bar\eta}_i} & ~~~{\gr U(1)_i ~~~i=1,2,3}~~\cr%
~~\bl{ {\bar\psi}_{1,\cdots,5}} & ~~~SO(10) $ $\cr%
~~\ma{{\bar\phi}_{1,\cdots,8}}  & ~~~{\ma SO(16)}$ $
\end{cases}
$$%
\begin{figure}[htbp]
  \centering
  $\gr{ V \longrightarrow V }$%
  \hspace{1cm}
  \raisebox{-0.5\height}{
    \includegraphics[width=4.5cm, bb=0 0 160 74, clip]{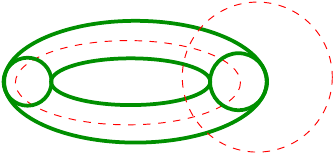}}%
  \hspace{1cm}%
  $\gr{ f \longrightarrow -e^{i\pi\alpha(f)}f }$
\end{figure}
\vspace{4mm}

$$\rd{{Z}~~=~~\sum_{all~ spin\atop structures}~%
  c{{\vec\alpha}\choose{\vec\beta}}~Z{{\vec\alpha}\choose{\vec\beta}}}
~~~~~~~~~~~~~~~~~~~~~~~~~~~~~~~~
$$
\vspace{4mm}

\bl{\hspace{1cm}{Models $\longleftrightarrow$ Basis vectors ~~+
~~ one--loop phases }}%
\vspace{4mm}

\bk{}
The early free fermionic models utilised a basic common set of
five basis vectors, commonly referred to as the NAHE--set \cite{nahe}
$\{{\bf 1}, S, {\bl b_1}, {\rd b_2}, {\gr b_3}\}$.
The subset $\{{\bf 1}, S\}$ generates a model with
$N=4$ spacetime supersymmetry and $SO(44)$ gauge group.
The basis vectors $\{{\bl b_1}, {\rd b_2}, {\gr b_3}\}$
correspond to the three twisted sectors of the $Z_2\times Z_2$
orbifold. They reduce $N=4$ spacetime supersymmetry
to $N=1$ and the $SO(44)$ gauge symmetry to
$SO(10)\times SO(6)^3\times E_8$. Additionally, these sectors
produce $3\times 16=48$ multiplets in the spinorial $16$
representation of $SO(10)$. The basis vectors of the NAHE--set are
augmented with three or four additional basis vectors, often
denoted as $\{\alpha, \beta, \gamma\}$ that reduce the gauge symmetry
to an $SO(10)$ subgroup that can be further broken to the
Standard Model gauge group by heavy Higgs states that exist
in the spectrum of the string models. Additionally, the
$\{\alpha, \beta, \gamma\}$ basis vectors reduce
the net number of generations to three generations.
The Standard Model light Higgs states are obtained
from the untwisted sector, or from twisted sectors
that produce states in the vectorial 10 representation
of $SO(10)$. The Standard Model mass terms then generically
arise from terms of the form $16\cdot16\cdot10$. 

The free fermionic formalism was used to develop
systematic classification of $Z_2\times Z_2$ heterotic--string
orbifolds. The method was developed progressively
initially with unbroken $SO(10)$ symmetry
and solely with respect to the number of spinorial $16$, anti--spinorial 
$\overline{16}$, and vectorial $10$, representations of $SO(10)$
\cite{SO10classi}. 
This led to the discovery of Spinor--Vector Duality (SVD) in the space of
fermionic $Z_2\times Z_2$ orbifold compactification, where the
duality transformation is induced by exchange of
GGSO phases \cite{svd}.
The classification was subsequently developed for models with some
unbroken $SO(10)$ subgroup and increasing complexity, enabling the
detailed analysis of large spaces of quasi--realistic vacua,
For example, the basis set that generates the Pati--Salam models
contains the thirteen basis vectors below
\vspace{4mm}

\leftline{\bl{${\underline{{\hbox{{\bl Classification of Pati--Salam
heterotic--string vacua}}}}}$}~~~~~~~~~~~}%
\vspace{2mm}

\rd{${\underline{{\hbox{{\bl Basis vectors:}}}}}$}

\vspace{4mm}
\gr{
${1}~=~\{\psi^\mu,\
\chi^{1,\dots,6},y^{1,\dots,6}, \omega^{1,\dots,6}~|~ %
\bar{y}^{1,\dots,6},\bar{\omega}^{1,\dots,6},%
\bar{\eta}^{1,2,3},%
\bar{\psi}^{1,\dots,5},\bar{\phi}^{1,\dots,8}\}$
\vspace{1mm}

$S~=~\{\psi^\mu,\chi^{1,\dots,6}\},$
\vspace{1mm}

$z_1~=~\{\bar{\phi}^{1,\dots,4}\},$
\vspace{1mm}

$z_2~=~\{\bar{\phi}^{5,\dots,8}\},$
\vspace{1mm}

$e_i~=~\{y^{i},\omega^{i}|\bar{y}^i,\bar{\omega}^i\}, \ i=1,\dots,6,$
~~~~~~~~~~~~~~~~~~$N=4$ Vacua }
\vspace{4mm}

\bl{%

$b_1~=~\{\chi^{34},\chi^{56},y^{34},y^{56}|\bar{y}^{34},%
\bar{y}^{56},\bar{\eta}^1,\bar{\psi}^{1,\dots,5}\},~~~~~~~~N=4\rightarrow N=2$
\vspace{1mm}

$b_2~=~\{\chi^{12},\chi^{56},y^{12},y^{56}|\bar{y}^{12},%
\bar{y}^{56},\bar{\eta}^2,\bar{\psi}^{1,\dots,5}\},~~~~~~~~N=2\rightarrow N=1$}

\vspace{4mm}

\rd{
$\alpha~=~\{{\bar\psi^{4,5}},{\bar\phi}^{1,2}\}$}
\rd{%
~~~~~~~~~~~~~
  \& ~~$SO(10)~\rightarrow~SO(6)\times SO(4)\times\cdots$}~%
\vspace{4mm}

\bk{    }

\noindent
The first ten basis vectors, ${\{\bf 1}, S, z_{1,2}, e_i \}$
preserve $N=4$ spacetime supersymmetry, where ${\{\bf 1}, S\}$
are those of the NAHE set, $z_{1,2}$ truncate the hidden sector
gauge group that arises from the Neveu--Schwarz sector from
$SO(16)$ to $SO(8)\times SO(8)$. Depending on the choices of
GGSO coefficients, the sectors $z_1$, $z_2$, $z_1+z_2$ and
\beq
x= {\bf1} +S + \sum_{i=1}^6 e_i +\sum_{k=1}^2 z_k =
\{{\bar\psi}^{1,\cdots, 5}, {\bar\eta}^{1,2,3}\}.
\label{xmap}
\eeq
may enhance the observable and hidden sector gauge groups.
With the exception of the $SU(6)\times SU(2)$ GUT model of ref.
\cite{su62}, enhancements of the observable gauge symmetry are
excluded. The hidden sector gauge group may be enhanced and
different aspects of BSM phenomenology will be discussed in section
\ref{bsmsp}.
The basis vectors $e_i$ correspond to shifts in the
internal directions of the compactified torus. 
The basis vectors $b_1$ and $b_2$ are the $Z_2\times Z_2$
orbifold twists and reduce the spacetime supersymmetry
to $N=1$. The third twisted plane is obtained as the vector
combination
\beq
b_3= b_1 + b_2 + X =
\{\chi^{12}, \chi^{34}, y^{12}, y^{34}  \vert
      {\bar y}^{12}, {\bar y}^{34}, {\bar\psi}^{1,\cdots, 5}, {\bar\eta}^{3}\},
\label{b3}
\eeq
where, with this convention, the sectors $b_i$ produce spacetime scalar
fields and the sectors $S+b_i$ produce spacetime fermionic fields. Finally,
the $\alpha$--vector breaks the $SO(10)$ GUT symmetry to the Pati--Salam
subgroup. The $SO(10)$ symmetry may be similarly broken to its
other subgroups. The enumeration of the models is obtained by
varying the one--loop GGSO phases. Only the
entries above the diagonal are independent, whereas those on
and below the diagonal are fixed by the modular invariant constraints.
In ref. \cite{smt}
it was shown that utilisation of the Satisfiability Modulo Theories
algorithm can reduce the computational running time by three 
orders of magnitude in some cases. 
%
%

\section{Fermion masses and mixing from string theory}

String theory gives rise to quasi--realistic models
that reproduce the structure of the Standard Model.
A common lore is that string theory gives rise to
$10^{500}$ vacua and that we do not know how to
select the correct one among them and therefore
the theory does not have any predictive power.
This is a vacuous statement. Advancing the understanding
of the parameters of the Standard Model, in particular
of its flavour parameters, mandates the synthesis of gravity
with the Standard Model. String theory provides the
most advanced contemporary framework to explore
this synthesis. We should, however, acknowledge
that our understanding of string theory is rudimentary,
{\it i.e.} we primarily understand string theory
in its static limits rather than an dynamical
theory. Hence, our understanding of string theory is
not yet sufficiently developed to investigate
dynamical questions, like cosmological evolution and
dynamical vacuum selection. While we should clearly
explore these questions with whatever means we
have, {\it e.g.} effective field theory limits
of string compactification, a complementary
direction is to study string solutions in the static
limit and their relation to the Standard Model parameters.

The flavour parameters of the Standard Model do not
find their origin in Grand Unified Theories (GUTs). In GUTs
one can assume any number of generations and their couplings
are free parameters. One of the remarkable predictions
of string theories is that the existence of
multiple generations is dictated by the properties
of the internal compactification. This in itself provide
an indication for the relevance of string theory for the Standard
Model data. More remarkably, however, is the fact that
the Standard Model fermion masses and mixing parameters
arise in all of the perturbative string constructions
to date from their coupling to
{\bf fundamental scalar states in perturbative string spectrum}.
Thus, if it turns out that the Higgs boson is a composite state
rather than a fundamental state, all of the perturbative
string models can be binned. Whether composite Higgs models can
be obtained in string theory remains to be seen. It is quite possible
that observation of a composite Higgs boson will nullify string
theory entirely. The experimental determination of the properties
of the Higgs boson are therefore the most urgent question in particle
physics \cite{DFGG, ForC}. 

The fermionic $Z_2\times Z_2$ orbifolds provide benchmark models
to explore how the Standard Model flavour parameters can be
calculated in string theory. The standard-like models 
\cite{mshsm} illustrate this point.
The twisted sectors $b_1$, $b_2$ and $b_3$ give rise to three generations. 
Three pairs of Electroweak Higgs doublets, 
$h_i,~{\bar h}_i, i=1,2,3$ are obtained
from the untwisted sector, and one or two additional pairs, 
$h_{\alpha\beta},~{\bar h}_{\alpha\beta}$, arise from the sector
$b_1+b_2+\alpha+\beta$.
The models contain additional states that
are $SO(10)$ singlets as well as exotic vector--like states that carry
fractional charges with respect to 
either the weak hypercharge or the extra $U(1)_{Z^\prime}$
symmetry in $SO(10)$ \cite{fc}.
Fermion mass terms in the superpotential have the form
\begin{equation}
    {cg}{f_if_j}h{{\left({{\langle\phi\rangle}\over{M}}\right)^{N-3}}}
\end{equation}
where $c$ are calculable coefficients from the tree level correlators;
$g$ is the gauge coupling at the unification scale;
$f_i$ and $f_j$ are fermionic states from the sectors
$b_{1,2,3}$; $h$ stands for the 
light Higgs scalar states in the Effective Field Theory (EFT)
limit; $M~\sim~10^{18}~GeV$ is related to the string scale; and
$\langle\phi\rangle$ are Vacuum Expectation Values (VEVs)
of Standard Model singlet fields.
These VEVs are of the order of $0.1M$ giving rise to fermion mass terms
in the low energy EFT that are suppressed relative to the leading 
top-quark mass term \cite{tqmp}. The calculation 
of Standard Model fermion masses gave rise to a viable prediction for
top quark mass \cite{tqmp},
prior to its experimental observation \cite{topdiscovery}.
The top quark Yukawa coupling is obtained at the
cubic level of the superpotential, whereas the Yukawa couplings for
the lighter quarks and leptons are obtained
from higher order terms in the superpotential.
The coefficients of the 
superpotential 
can be calculated using Conformal Field Theory methods
 \cite{superpoterm}. The 
VEVs of the SM singlet field in the higher order terms 
are extracted from analysis of the
supersymmetric flat directions.
This analysis gives effective Yukawa couplings at the string
scale for the Standard Model fermionic states. 
The Yukawa couplings at the string 
scale are extrapolated to the electroweak scale using the
Minimal Supersymmetric Standard Model (MSSM) Renormalisation
Group Equations (RGEs).
The gauge coupling at the string scale is taken to be
compatible with the value 
required by gauge coupling unification. 

The investigations to date included analysis 
of generation mass hierarchy and
Cabibbo--Kobayashi--Maskawa (CKM) mixing \cite{CKM}.
An illustration is provided in eq. (\ref{cabibbomixing}) 
\begin{equation}
    M_d\sim\left(
\begin{matrix}
 \epsilon &{{V_2{\bar V}_3\Phi_{\alpha\beta}}\over{M^3}} &0 \cr
          {{V_2{\bar V}_3\Phi_{\alpha\beta}\xi_1}\over{M^4}} &
          {{{\bar\Phi}_2^-\xi_1}\over{M^2}} &0 \cr
    0 &        0 &{{\Phi_1^+\xi_2}\over{M^2}}\cr
\end{matrix}
\right)v_2,
\label{cabibbomixing}
\end{equation}
with 
$$\epsilon<10^{-8},~ 
\frac{V_2{\bar V}_3\Phi_{\alpha\beta}}{M^3}~=~\frac{\sqrt{5}~g^6}{64~\pi^3}
~\approx ~2-3\times 10^{-4},$$
Diagonalising $M_D$ by a bi--unitary transformation yields the 
two generation mixing matrix \cite{FH1}
$$~~\vert V\vert~\sim~
\left(
\begin{matrix}
0.98&0.2&0\cr 
 0.2&0.98&0\cr 
 0&0&1\cr
\end{matrix}
\right),$$
whereas solutions with three generation mixing are considered in 
\cite{CKM}.

These results shows that string theory provides the arena to
calculate the parameters of the Standard Model from a fundamental
theory of quantum gravity. However, it all rests on the existence
of a fundamental scalar electroweak doublet states in the
massless spectrum of the string models that couple to the
fundamental fermionic states. The fermionic $Z_2\times Z_2$
orbifolds provide concrete models in which this analysis
is developed in detail. The urgent question in this context
is the experimental elucidation of the Higgs boson properties.
Luckily, the experimental discovery of the Higgs resonance
at $\sim 125GeV$ puts this holy grail within experimental
reach. The most important parameter is the triple Higgs
coupling that will shed light on the symmetry breaking potential
of the Standard Model. In section \ref{triplehiggscoupling} I
discuss this question in two of the experimental options that
may be realised in the not too distant future.

\section{Triple Higgs coupling}\label{triplehiggscoupling}

The future experimental particle physics program was of
communal scrutiny over the past few years\footnote{This section
was prepared with Claude OPUS 5.5}. With the LHC discovery of
a scalar resonance compatible with the Standard Model Higgs
boson the complete structure of the Standard Particle Model
was confirmed experimentally, concluding successfully a journey
that started over a century earlier with the discovery of the
electron by J.J. Thompson.
The leading proposal for the future collider program is
a Future Circular Collider (FCC) with an initial lepton phase
to be followed by an hadron phase. The lepton phase will
improve the precision measurements of the electroweak sector
and the top quark. Its higher projected energy reach is
of order $350{\rm GeV}$. It will perform precision measurements
of the Higgs couplings to fermions and vector boson, but will have very
limited capacity to measure the Higgs triple
coupling. The hadronic phase is planned to start operations
in the 2070s. It will utilise Niobium Tin (${\rm Nb}_3{\rm Sn}$)
superconducting alloy technology which will enable production
of magnets with 14--16 Tesla magnetic fields, and a projected
84TeV Centre of Mass (CoM) energy. Over the past several years
we advocated the construction of a circular hadron collider
that uses Niobium Titanium (NbTi) superconducting alloy technology,
with 8--10 Tesla magnets and 50TeV CoM energy \cite{SZpUSSC, DFGG, ForC}.
Below I label them as FCC100 and FCC50. The trade off of FCC50 is that
the magnet technology is available and established, whereas the
\nbsn~ technology will require 25--30 years to develop, if at all.
To appreciate the magnitude of the task, it has to be appreciated
that the FCC experiments will require $\sim91$km of magnets that
have to be stable ({\it i.e.} not quench) over a period of $\sim$30 years.
It mandates a robust magnet design that can be produced on an
industrial scale.
The cost of \nbsn~ magnets is at present a factor of 6 more expensive than
\nbti~ magnets. 
A good overview of the enormity of the challenge is found in \cite{TVSSC}.

Below a comparative projection study is shown of
constraints on the trilinear Higgs self--coupling at
FCC--ee at $\sqrt{s}=350$~GeV versus FCC--hh at $\sqrt{s}=50$~TeV.
The discussion is only for illustration purpose. The analysis
of the FCC50 is scaled down version of the FCC100. 
\subsection{Synopsis}

The sensitivity of two Future Circular Collider configurations to the
trilinear Higgs self-coupling is compared,
parameterised by $\kl=\lambda_3/\lambda_3^{\rm SM}$.
At an $\ee$ collider running at $\sqrt{s}=350$~GeV (FCC--ee),
double-Higgs production is
kinematically suppressed,
and $\kl$ enters only through the one--loop corrections
it induces in single-Higgs processes ($ZH$ and $WW$-fusion).
At a $pp$ collider with
$\sqrt{s}=50$~TeV (a reduced-energy FCC--hh),
$\kl$ is measured directly in
$gg\to HH$. A simple, transparent likelihoods is built for both.
For FCC--ee 
inclusive and $b\bar b$-tagged single-Higgs rates are fitted.
For FCC50 the published
100TeV $HH$ projections are rescaled
to 50TeV, using the $gg\to HH$ cross section and luminosity.
A 350GeV run on its own can bound $\kl$ only if all other Higgs couplings are
assumed to be SM-like, giving $\delta\kl\simeq{}^{+68}_{-52}\%$ (2 IPs) and
${}^{+48}_{-40}\%$ (4 IPs) at 68\%~CL.
If the Higgs--vector coupling is left free, the
350GeV data alone lose essentially all sensitivity,
$\delta\kl\sim\pm240\%$; adding the
240GeV run restores $\delta\kl\simeq\pm47\%$ (4 IPs), or
$\pm34\%$ when combined with HL--LHC.
FCC50 with $30\abinv$ reaches
$\delta\kl\simeq\pm6\%$ (statistics only) and
${}^{+9.5}_{-8.8}\%$ (with systematics),
about 1.2--1.8 times worse than at 100TeV but
still 4--7 times better than any FCC--ee scenario.
The two machines are therefore complementary
rather than competing. FCC--ee provides a
model-dependent, indirect determination at the
tens-of-percent level early in the
programme. FCC50 provides the direct,
percent-level measurement, and the precision single--Higgs
and top-quark inputs from FCC--ee feed into it.

After electroweak symmetry breaking, the Higgs potential reads
\begin{equation}
  V(h) = \tfrac12 m_H^2 h^2 + \kl\,\lambda_3^{\rm SM} v\,h^3 +
  \tfrac14\kappa_4\lambda_4^{\rm SM}h^4,
  \qquad \lambda_3^{\rm SM}=\lambda_4^{\rm SM}=
  \frac{m_H^2}{2v^2}\simeq 0.13 .
\end{equation}
Measuring $\kl$ tests the shape of the potential directly.
That shape governs the nature of the
electroweak phase transition and is sensitive to extended scalar sectors, which
can shift $\kl$ by $\mathcal{O}(1)$ while leaving single--Higgs
couplings within a few percent of the SM.
The HL--LHC is expected to reach only $\kl\in[0.5,1.5]$ at 68\%~CL
(ATLAS+CMS combination, HL/HE-LHC Yellow Report~\cite{YR2019}).
The question for future colliders is how far beyond this they can go.

There are two complementary strategies:
\begin{enumerate}
\item \textbf{Indirect (FCC--ee).}
  Close to threshold, $\ee\to ZHH$ is negligible.
  At $\sqrt s=350$GeV it is barely open, because $m_Z+2m_H\simeq341$GeV.
  However, $\kl$ modifies single-Higgs production at next--to--leading
  order through a
  vertex correction and the Higgs wave-function
  renormalisation~\cite{McCullough2014,Degrassi2016,DiVita2018}.
  This contribution depends on energy,
  and that is the only handle that separates it from tree-level coupling shifts.
\item
  \textbf{Direct (FCC--hh).}
  In $gg\to HH$, $\kl$ enters at leading order through the
  triangle diagram, which interferes destructively
  with the box diagram~\cite{Mangano2020,FCChhCDR}.
\end{enumerate}
The FCC baseline foresees FCC--ee runs at 240~GeV and in the $t\bar t$ region
(340--365~GeV), followed by FCC--hh. FCC--hh was designed for
100~TeV in the CDR~\cite{FCCeeCDR,FCChhCDR}.
The 2025 Feasibility Study revised this to
$\approx$85~TeV~\cite{FCCFS2025}, and lower--field magnet
options correspond to energies around 50TeV.
Here the configuration of a
350~GeV $\ee$ run and a 50~TeV $pp$ machine
is quantified.
\subsection{Collider scenarios}
\begin{table}[!htbp]
\centering
\caption{Collider configurations assumed in this study.
  FCC--ee luminosities follow the
  CDR (2 interaction points, IPs) and the 2025 Feasibility--Study
  run plan (4 IPs), with the top--region
  run placed at 350GeV.
  The 240GeV run is included only where stated.}
\label{tab:scenarios}
\small
\begin{tabular}{lccc}
\toprule
Machine & $\sqrt{s}$ & $\int\!\mathcal L\,dt$ & Primary $\kl$ probe \\
\midrule
FCC--ee (2 IP)       & 350GeV [+240GeV] & $1.5\abinv$ [+$5\abinv$]   & NLO effects in $ZH$, $\nu\bar\nu H$ \\
FCC--ee (4 IP)       & 350GeV [+240GeV] & $2.7\abinv$ [+$10.8\abinv$] & NLO effects in $ZH$, $\nu\bar\nu H$ \\
FCC--hh (this study) & 50TeV  & $20$--$30\abinv$ & $gg\to HH$ (mainly $b\bar b\gamma\gamma$) \\
FCC--hh (reference)  & 100TeV & $30\abinv$ & $gg\to HH$ (mainly $b\bar b\gamma\gamma$) \\
HL--LHC (reference)  & 14TeV  & $3\abinv$ ($\times2$ exp.) & $gg\to HH$ \\
\bottomrule
\end{tabular}
\end{table}

\begin{figure}[!htbp]
\centering
\includegraphics[width=32pc]{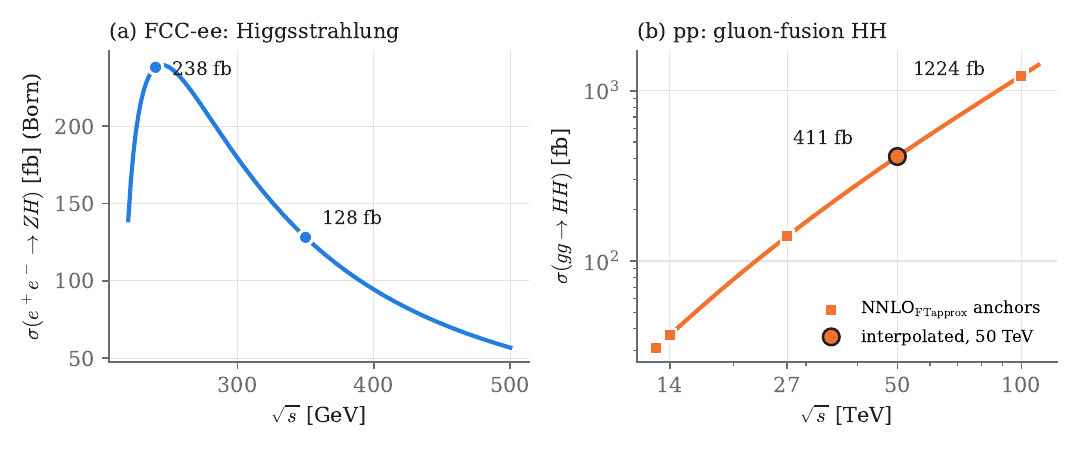}
\caption{(a) Born-level $\ee\to ZH$ cross section
  (unpolarised beams, no ISR) as a function of $\sqrt s$.
  (b) $gg\to HH$ cross section at NNLO$_{\rm FTapprox}$.
  The squares are published values at
  13, 14, 27 and 100~TeV, and the curve is a log--log
  cubic-spline interpolation, giving
$\sigma_{HH}(50\,\mathrm{TeV})\approx411$~fb.}
\label{fig:xsec}
\end{figure}

Figure~\ref{fig:xsec} shows the relevant production cross sections.
At FCC-ee the
Higgsstrahlung rate falls from $\approx240$~fb (Born level) at
240~GeV to $\approx130$~fb at 350~GeV, while
$WW$-fusion becomes a usable second channel. At $pp$ colliders,
$\sigma(gg\to HH)$
grows by a factor $\approx3.0$ between 50 and 100~TeV.

\subsection{FCC-ee at 350 GeV: indirect determination}
\subsubsection{Model}
Following Refs.~\cite{McCullough2014,Degrassi2016,DiVita2018}, the signal strength of a
single-Higgs process $i$ at centre-of-mass energy $\sqrt s$ is
\begin{equation}
  \mu_i(\kl,\kV)\;=\;\kV^2\;\frac{1+\kl\,
    C_1^{i}(\sqrt s)}{1+C_1^{i}(\sqrt s)}\;
\frac{Z_H(\kl)}{Z_H(1)},~~
Z_H(\kl)=\frac{1}{1-\kl^2\,\delta Z_H},~~
\delta Z_H=-1.536\times10^{-3}.
\label{eq:mu}
\end{equation}
Here $\kV$ rescales the $HZZ$ and $HWW$ couplings, assumed equal by custodial symmetry.
For $b\bar b$-tagged channels a free factor $\mu_{bb}=\mathrm{BR}(H\to b\bar b)/\mathrm{BR}_{\rm SM}$ multiplies $\mu_i$.
The $\kl^2$ term in $Z_H$ makes the likelihood non-Gaussian for large $|\kl|$, and it produces the secondary minimum
visible in Fig.~\ref{fig:eechi2}. The $C_1$ coefficients are listed in Table~\ref{tab:c1}.
The key point is that $C_1^{ZH}$ falls by $\approx40\%$ between 240 and 350~GeV. This energy dependence is what breaks the
$\kl$--$\kV$ degeneracy.

\begin{table}[!htbp]
\centering
\caption{Linear $\kl$ sensitivity coefficients $C_1$ of single-Higgs cross sections
(approximate values from Refs.~\cite{McCullough2014,DiVita2018}). A 10\% change in $C_1$
changes $\delta\kl$ by $\approx10\%$.}
\label{tab:c1}
\begin{tabular}{lcc}
\toprule
Process & $C_1$ at 240 GeV & $C_1$ at 350 GeV \\
\midrule
$\ee\to ZH$          & 0.0170 & 0.0106 \\
$\ee\to\nu\bar\nu H$ ($WW$ fusion) & 0.0064 & 0.0059 \\
\bottomrule
\end{tabular}
\end{table}

\subsubsection{Inputs}
The projected precisions are taken from the FCC-ee CDR~\cite{FCCeeCDR} (2 IPs). The 365~GeV
numbers are used for the 350~GeV run, and the $\nu\bar\nu H$ precision is inflated by $\approx10\%$
to account for the smaller $WW$-fusion rate. For 4 IPs, all precisions are scaled by
$\sqrt{\mathcal L_{\rm 2IP}/\mathcal L_{\rm 4IP}}$. The inputs are listed in Table~\ref{tab:eeinputs}.
Correlations are neglected, as are theory uncertainties on the SM predictions, which would have to be
controlled at the $\lesssim0.5\%$ level.

\begin{table}[!htbp]
\centering
\caption{Relative precisions on the single-Higgs observables used in the FCC-ee fit.}
\label{tab:eeinputs}
\begin{tabular}{llcc}
\toprule
$\sqrt s$ & Observable & 2 IP & 4 IP \\
\midrule
\multirow{3}{*}{240 GeV} & $\sigma_{ZH}$ (recoil, inclusive) & 0.50\% & 0.34\% \\
 & $\sigma_{ZH}\times\mathrm{BR}(b\bar b)$ & 0.30\% & 0.20\% \\
 & $\sigma_{\nu\bar\nu H}\times\mathrm{BR}(b\bar b)$ & 3.1\% & 2.1\% \\
\midrule
\multirow{3}{*}{350 GeV} & $\sigma_{ZH}$ (recoil, inclusive) & 0.90\% & 0.67\% \\
 & $\sigma_{ZH}\times\mathrm{BR}(b\bar b)$ & 0.50\% & 0.37\% \\
 & $\sigma_{\nu\bar\nu H}\times\mathrm{BR}(b\bar b)$ & 1.0\% & 0.75\% \\
\bottomrule
\end{tabular}
\end{table}

\subsubsection{Fit scenarios and results}
\begin{figure}[!htbp]
\centering
\includegraphics[width=24pc]{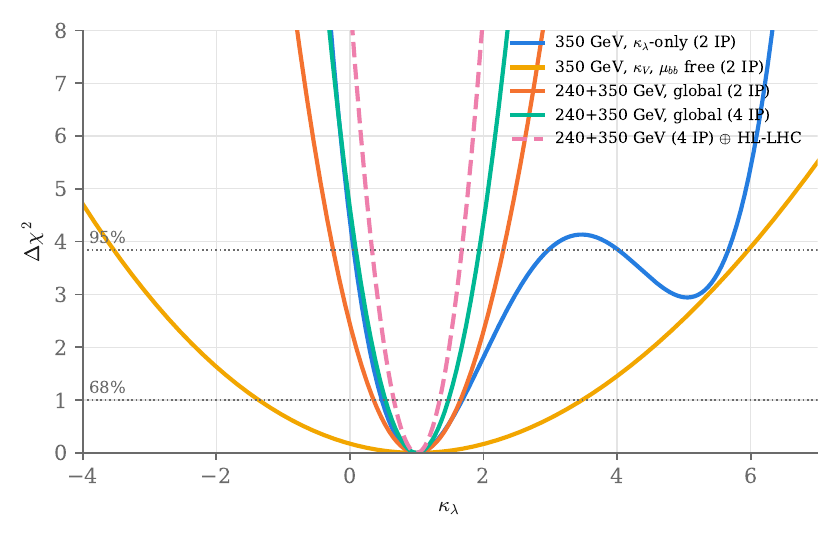}
\caption{Profile $\Delta\chi^2$ for $\kl$ at FCC-ee. Running at a single energy (yellow) leaves $\kl$
unconstrained once $\kV$ floats. The 240+350~GeV lever arm restores sensitivity at the $\approx50\%$ level.}
\label{fig:eechi2}
\end{figure}

\begin{figure}[!htbp]
\centering
\includegraphics[width=24pc]{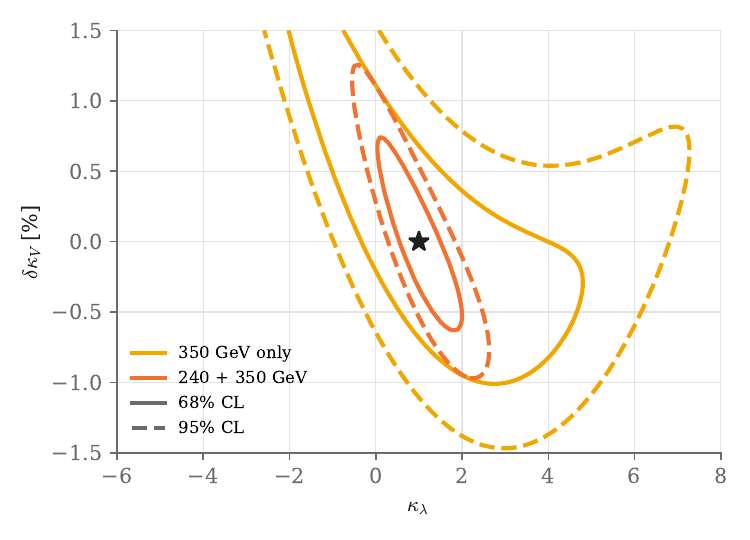}
\caption{68\% and 95\% CL contours in the $(\kl,\delta\kV)$ plane, with $\mu_{bb}$ profiled.
A 0.1\% shift in $\kV$ mimics a $\Delta\kl\approx0.1$--$0.2$ shift. The flat direction of the 350~GeV-only fit
is closed by adding the 240~GeV run, because $C_1^{ZH}$ differs between the two energies.}
\label{fig:ee2d}
\end{figure}

We build $\chi^2=\sum_i(\mu_i-1)^2/\sigma_i^2$ (Asimov data set at the SM point) and profile all
parameters other than $\kl$. Four scenarios are considered:
(i) \emph{$\kl$-only}: $\kV=\mu_{bb}=1$ fixed;
(ii) \emph{350~GeV, global}: $\kV$ and $\mu_{bb}$ free;
(iii) \emph{240+350~GeV, global};
(iv) as (iii), combined with an HL-LHC constraint $\kl=1\pm0.5$.
The results are shown in Table~\ref{tab:eeres} and Figs.~\ref{fig:eechi2}--\ref{fig:ee2d}.

\begin{table}[!htbp]
\centering
\caption{FCC-ee projected constraints on $\kl$ (SM-like data). Intervals are defined by $\Delta\chi^2=1$ and $3.84$.}
\label{tab:eeres}
\small
\begin{tabular}{llccc}
\toprule
Scenario & Free parameters & 68\% CL & 95\% CL & $\delta\kl$ (68\%) \\
\midrule
350 GeV, 2 IP & $\kl$ & $[0.48,\,1.68]$ & $[0.06,\,2.97]\cup[4.0,\,5.7]$ & ${}^{+68}_{-52}\%$ \\
350 GeV, 4 IP & $\kl$ & $[0.60,\,1.48]$ & $[0.27,\,2.12]$ & ${}^{+48}_{-40}\%$ \\
350 GeV, 2 IP & $\kl,\kV,\mu_{bb}$ & $[-1.36,\,3.48]$ & $[-3.5,\,6.0]$ & $\pm240\%$ \\
240+350 GeV, 2 IP & $\kl,\kV,\mu_{bb}$ & $[0.36,\,1.66]$ & $[-0.25,\,2.30]$ & $\pm65\%$ \\
240+350 GeV, 4 IP & $\kl,\kV,\mu_{bb}$ & $[0.53,\,1.47]$ & $[0.09,\,1.94]$ & $\pm47\%$ \\
240+350 GeV, 4 IP $\oplus$ HL-LHC & $\kl,\kV,\mu_{bb}$ & $[0.66,\,1.34]$ & $[0.33,\,1.68]$ & $\pm34\%$ \\
\bottomrule
\end{tabular}
\end{table}

\subsection{FCC-hh at 50 TeV: direct measurement in $gg\to HH$}
\subsubsection{Model}
The $\kl$ dependence of the total rate is quadratic,
\begin{equation}
\frac{\sigma_{HH}(\kl)}{\sigma_{HH}^{\rm SM}} = A + B\,\kl + C\,\kl^2,\qquad
(A,B,C)=(2.246,\,-1.592,\,0.346),
\label{eq:hh}
\end{equation}
using NLO coefficients~\cite{YR2019}. These have a mild energy dependence, which we neglect.
At $\kl=1$, $d\ln\sigma/d\kl=B+2C\simeq-0.90$, so a measurement of $\sigma_{HH}$ to $x\%$ gives
$\delta\kl\approx1.1\,x\%$. The rate alone has a second solution near $\kl\approx3.6$. In practice this is
removed by the $m_{HH}$ spectrum, which is very sensitive to $\kl$ near threshold~\cite{Mangano2020}.
We therefore quote intervals around the SM solution.

\subsubsection{Calibration and scaling}
Instead of re-simulating detector-level analyses, we calibrate to the most detailed published
FCC-hh study~\cite{Mangano2020}. At $\sqrt s=100$~TeV with $30\abinv$, the $b\bar b\gamma\gamma$-led combination
gives $\delta\kl=3.4\%$ (statistics-dominated) to $7.8\%$ (conservative systematics) at 68\%~CL.
This fixes an effective statistical precision on $\mu_{HH}$, $s_{\rm stat}^{100}=3.06\%$, and a residual
systematic $s_{\rm sys}=6.3\%$. We then scale to 50~TeV, assuming the signal-to-background ratio
stays the same; this holds approximately because the dominant backgrounds ($t\bar tH$, $gg$-initiated QCD $b\bar b\gamma\gamma$)
are also gluon-initiated:
\begin{equation}
s_{\rm stat}(\sqrt s,\mathcal L)=s_{\rm stat}^{100}\sqrt{\frac{\sigma_{HH}(100)\cdot30\abinv}{\sigma_{HH}(\sqrt s)\,\mathcal L}},
\qquad s_{\mu}=\sqrt{s_{\rm stat}^2+s_{\rm sys}^2}.
\end{equation}
As a robustness test we also degrade $S/B$ by 30\% at 50~TeV.

\begin{table}[!htbp]
\centering
\caption{$gg\to HH$ cross sections (NNLO$_{\rm FTapprox}$; 50~TeV interpolated) and expected
event counts for $30\abinv$, before selection. $\mathrm{BR}(b\bar b\gamma\gamma)=2.64\times10^{-3}$.}
\label{tab:hhxs}
\begin{tabular}{lccc}
\toprule
$\sqrt s$ & $\sigma_{HH}$ [fb] & $N_{HH}$ ($30\abinv$) & $N_{b\bar b\gamma\gamma}$ ($30\abinv$) \\
\midrule
14 TeV  & 36.7  & $1.1\times10^{6}$ & $2.9\times10^{3}$ \\
27 TeV  & 139.9 & $4.2\times10^{6}$ & $1.1\times10^{4}$ \\
\textbf{50 TeV} & \textbf{411} & $\mathbf{1.2\times10^{7}}$ & $\mathbf{3.3\times10^{4}}$ \\
100 TeV & 1224  & $3.7\times10^{7}$ & $9.7\times10^{4}$ \\
\bottomrule
\end{tabular}
\end{table}

\subsubsection{Results}
\begin{figure}[!htbp]
\centering
\includegraphics[width=24pc]{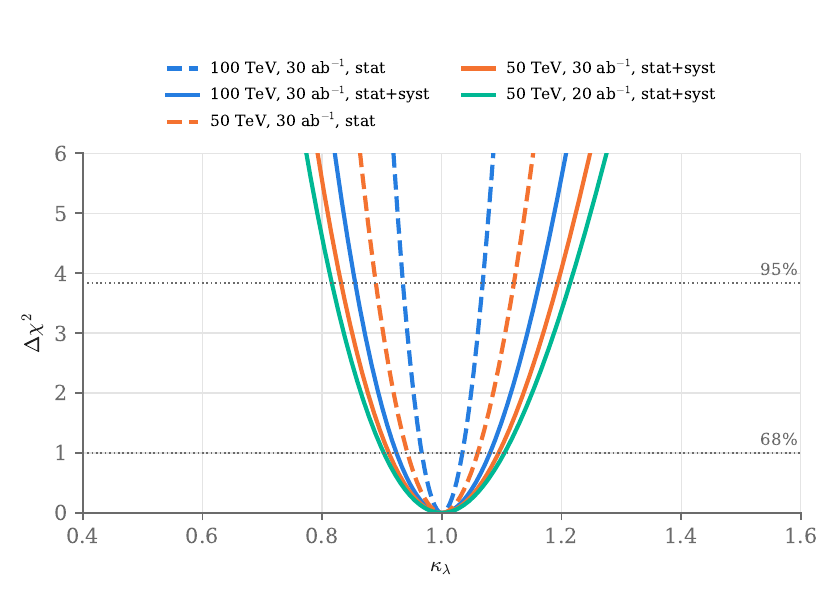}
\caption{Rate-based profile $\Delta\chi^2(\kl)$ near the SM point at FCC-hh, for 50 and 100~TeV.}
\label{fig:hh}
\end{figure}

\begin{figure}[!htbp]
\centering
\includegraphics[width=24pc]{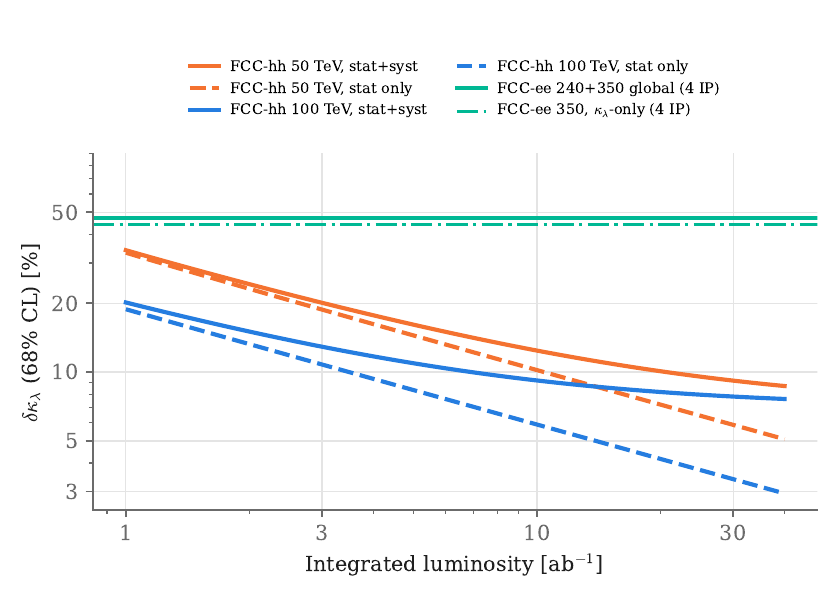}
\caption{Symmetrised 68\% CL precision on $\kl$ as a function of integrated luminosity.
FCC-hh at 50~TeV matches the best FCC-ee result (horizontal lines) with less than $1\abinv$.
With systematics included, the 50~TeV curve saturates near 9\%.}
\label{fig:lumi}
\end{figure}

Table~\ref{tab:hhres} and Figs.~\ref{fig:hh}--\ref{fig:lumi} show the projected FCC-hh constraints.

\begin{table}[!htbp]
\centering
\caption{FCC-hh projected constraints on $\kl$ around the SM solution.}
\label{tab:hhres}
\small
\begin{tabular}{lcccc}
\toprule
Scenario & $s_\mu$ & 68\% CL & 95\% CL & $\delta\kl$ (68\%) \\
\midrule
100 TeV, $30\abinv$, stat only (calibration) & 3.1\% & $[0.966,\,1.034]$ & $[0.935,\,1.068]$ & $\pm3.4\%$ \\
100 TeV, $30\abinv$, stat+syst (calibration) & 7.0\% & $[0.924,\,1.080]$ & $[0.855,\,1.163]$ & ${}^{+8.0}_{-7.6}\%$ \\
\midrule
50 TeV, $30\abinv$, stat only & 5.3\% & $[0.943,\,1.060]$ & $[0.890,\,1.121]$ & ${}^{+6.0}_{-5.7}\%$ \\
50 TeV, $30\abinv$, stat+syst & 8.2\% & $[0.912,\,1.095]$ & $[0.832,\,1.194]$ & ${}^{+9.5}_{-8.8}\%$ \\
50 TeV, $20\abinv$, stat+syst & 9.0\% & $[0.903,\,1.105]$ & $[0.816,\,1.215]$ & ${}^{+10.5}_{-9.7}\%$ \\
50 TeV, $30\abinv$, stat+syst, $S/B\times0.7$ & 8.7\% & $[0.906,\,1.101]$ & $[0.822,\,1.206]$ & ${}^{+10.1}_{-9.4}\%$ \\
\bottomrule
\end{tabular}
\end{table}

\clearpage
\begin{table}[!htbp]
\raggedright
\caption{Head-to-head comparison (68\% CL, SM-like data).}
\label{tab:compare}
\small
\hspace*{-1.5cm}
\begin{tabular}{p{4.2cm}p{4.8cm}p{5.2cm}}
\toprule
 & FCC-ee, 350 GeV & FCC-hh, 50 TeV \\
\midrule
Process & $ZH$, $\nu\bar\nu H$ at NLO in $\kl$ & $gg\to HH$ at LO in $\kl$ \\
$\kl$ sensitivity per unit & $\partial\ln\sigma/\partial\kl\approx0.6$--$1.1\%$ & $\partial\ln\sigma/\partial\kl\approx-90\%$ \\
Best single-machine $\delta\kl$ & $\pm(40$--$70)\%$ ($\kl$-only); $\pm(47$--$65)\%$ (with 240 GeV, global) & $\pm6\%$ (stat), ${}^{+9.5}_{-8.8}\%$ (stat+syst) \\
With HL-LHC & $\pm34\%$ & $\approx\pm9\%$ (HL-LHC negligible) \\
Model dependence & High: requires a global fit ($\kappa$ or SMEFT); needs $\ge$2 energies & Low: direct; depends on $y_t$ and $c_{gg}$-type operators \\
Dominant limitation & $\kV$/EFT degeneracies, SM theory precision & Background systematics, $\gamma$/$b$ ID \\
Discovery of $\kl\neq0$ & $\approx2\sigma$ (4 IP) & $\gg5\sigma$ \\
\bottomrule
\end{tabular}
\end{table}

\begin{figure}[!htbp]
\centering
\includegraphics[width=24pc]{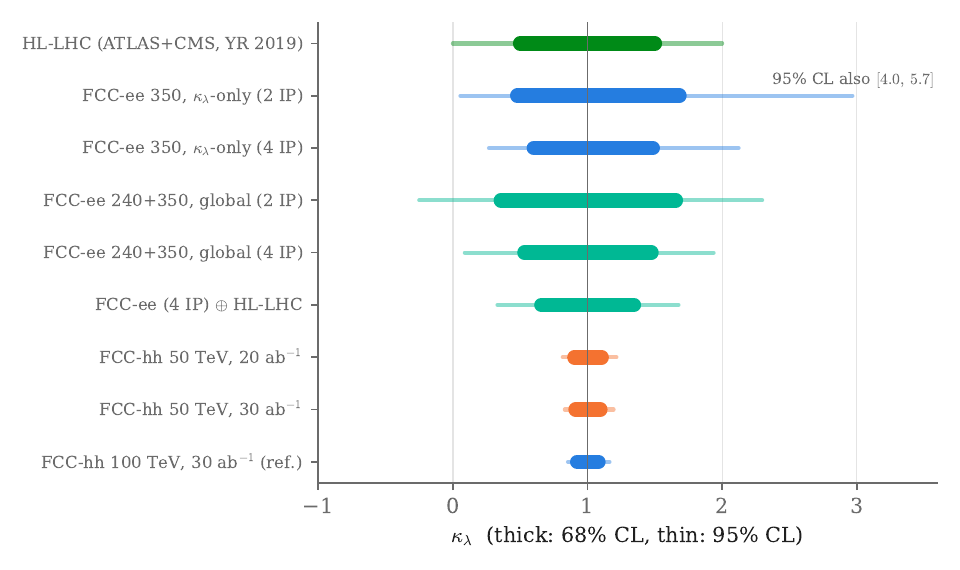}
\caption{Summary of projected 68\% (thick) and 95\% (thin) CL
  intervals on $\kl$.
HL-LHC is shown for reference~\cite{YR2019}.}
\label{fig:summary}
\end{figure}

The main findings are:
\begin{enumerate}
\item \textbf{FCC-hh at 50 TeV is 4--7 times more precise than FCC-ee at 350 GeV} in all scenarios considered.
  The gap comes mostly from the size of the sensitivity: $\kl$ changes $\sigma_{HH}$ by $\mathcal O(1)$,
  but changes single-Higgs rates by only $\mathcal O(1\%)$.
\item \textbf{Halving the energy of the $pp$ machine costs a factor $\approx1.8$ in statistical precision}
  ($\sqrt{3.0}$ from the cross section). Once systematics are included, the loss shrinks to $\approx1.2$,
  because both machines become systematics-limited. A 50~TeV collider still reaches $\delta\kl\lesssim10\%$,
  which is enough to test the $\mathcal O(20$--$100\%)$ deviations typical of scenarios with a strong
  first-order electroweak phase transition.
\item \textbf{A 350~GeV $\ee$ run alone cannot determine $\kl$ in a model-independent way.} Its
  sensitivity depends on the energy dependence of $C_1$, so it must be paired with the 240~GeV
  (or 365~GeV) run. In a full SMEFT fit with energy-growing contact operators, the precision degrades further.
  Published global analyses quote $\delta\kl\approx\pm(30$--$50)\%$ for FCC-ee~\cite{DiVita2018,ESU2020},
  which is consistent with our $\kappa$-framework estimate.
\item \textbf{The two machines are complementary.} FCC-ee measures $y_t$ (via the 350~GeV threshold scan
  and indirectly), $\kV$, BR($b\bar b$) and BR($\gamma\gamma$) at the per-mille to percent level. These
  measurements remove the main parametric uncertainties in the FCC-hh $HH$ interpretation. In turn, an FCC-hh
  measurement of $\kl$ fixes the $\kl$ direction in the FCC-ee global fit, which improves its other couplings.
\end{enumerate}

\subsection{Limitations}
\begin{itemize}
\item The FCC-ee fit uses the $\kappa$ framework with three parameters. A full SMEFT fit, including $c_{ZZ}$,
  $c_{Z\Box}$, $c_{\gamma\gamma}$, electroweak-precision constraints and polarisation-free $\ee$ data,
  typically worsens $\delta\kl$ by a factor 1--1.5. The $C_1$ values are approximate to $\sim$10\%.
\item SM theory uncertainties on single-Higgs cross sections (needed at $\lesssim0.3\%$) are neglected.
\item The FCC-hh result is a calibrated scaling, not an independent simulation. It assumes the 100~TeV
  detector performance and a constant $S/B$, and it ignores pile-up differences and any change in the optimal analysis
  at lower energy. It also neglects other channels ($b\bar b\tau\tau$, $b\bar b4\ell$, $b\bar bZZ$) beyond what is already
  absorbed in the calibration.
\item The $\sigma_{HH}(\kl)$ coefficients in Eq.~\eqref{eq:hh} are 13~TeV values; their mild energy dependence is
  absorbed by the calibration at 100~TeV but not re-derived at 50~TeV.
\item All results assume SM-like data (Asimov). For $\kl$ far from 1, the FCC-ee likelihood becomes
  strongly non-Gaussian (Fig.~\ref{fig:eechi2}).
\end{itemize}

\section{Beyond the Standard Model}\label{bsmsp}

The primary objective of a new experiment is to challenge the established
mathematical paradigms that account for the available experimental data.
An experiment is deemed successful if it is able to measure more precisely
the parameters of the prevailing theoretical framework, and
constrain the parameters of plausible well motivated extensions.
One can question what consists of well motivated extensions, {\it e.g.}
extensions that include substantial number of new parameters and
fields do not necessarily constitute well motivated extensions.  
Discovery of new physics comes about from the failure of the
established theory.

A theory which is successful in accounting for the
available data may make predictions that are beyond the reach of
contemporary experiment and these predictions should be tested by
further experiments.

The Standard Model has several sortcomings. One can address the problems
using quantum field theory models. We can amend the Standard Model
by adding ad hoc fields and symmetries that can address one
or more of the Standard Model problems. Well motivated examples
include; the insufficient amount of matter to account for astrophysical
and cosmological data; the possible need for dark energy to explain
astrophysical and cosmological data; the absence of CP violation in the
strong sector of the Standard Model, which is allowed in the
Standard Model but is highly suppressed observationally; the
large separation of scales between the electroweak and Higgs scale that
governs the strength of the interactions in the Standard Model
versus the Planck scale that governs the strength of
the gravitational interaction.

An alternative to using quantum field theories to build models that
aims to address these questions, is to seek guidance from string theory,
or, for that matter, from any framework that aim to synthesise the Standard
Model with gravity. String theory makes definite predictions. As
discussed above, perturbative string models can accommodate the
Standard Model and predict that the Higgs boson is a fundamental
scalar state rather than a composite state. Moreover, string
constructions predict that quasi--realistic chiral
models necessarily contain additional definite symmetries and states beyond
the Standard Model. It is therefore natural to explore
the remedies to the Standard Model shortcomings in
phenomenological string models.

One example is the possible existence of additional $U(1)$ symmetries
beyond the Standard Model.
Extra $U(1)$ symmetries inspired by string theory
have been a widely researched topic since the mid--eighties
\cite{zpreports}.

String derived $Z^\prime$ models with $E_6$ embedding
proved more difficult to obtain.
The $E_6$ gauge symmetry is broken
at the string level and one of the extra
family--universal $U(1)$ symmetry becomes
anomalous \cite{auone}, and must be
broken at the string scale.
The string vacua contain $U(1)$ symmetries
that do not have an
$E_6$ embedding but gauge coupling unification favours
those that do \cite{zpgcu}. 
An anomaly free $U(1)$ with $E_6$ embedding can be obtained
by embedding the extra
$U(1)$ in a non--Abelian group factor as in the
$SU(6)\times SU(2)$ string GUT model \cite{su62}.
Self--duality under Spinor--Vector duality
\cite{svd} was used 
in \cite{frzprime}
to derive a string model in which the
chiral three generations
form complete $E_6$ multiplets,
while the $E_6$ gauge symmetry
is broken. 
The extra $U(1)\in E_6$ is then anomaly free.

The heavy Higgs states in the string derived $Z^\prime$ model
are restricted, 
and allow a unique
combination of $U(1)$ symmetries to remain unbroken down to
low energy scales \cite{zppheno, McFG, wdm}, which is
given by
\beq
U(1)_{Z^\prime}=\frac{1}{5}\left(U(1)_C-U(1)_L\right) -U(1)_{\zeta}\nonumber
\eeq
in terms of the worldsheet $U(1)$ currents \cite{frzprime}, where
$U(1)_C$ \& $U(1)_L$ are embedded in $SO(10)$ and $U(1)_\zeta\notin SO(10)$.
The existence of an unbroken extra $U(1)$ symmetry
down to the TeV scale is motivated from the solution that
it provides for the suppression of the $\mu$--parameter
in supersymmetric extensions of the Standard Model.
Supersymmetric models require two electroweak Higgs
doublets in vector--like representation and their mass scale is
controlled by the $\mu$--parameter.
The $\mu$ parameters in supersymmetric models is not protected
by a symmetry. It is fixed by hand to produce a light Higgs
mass eigenstate compatible with the Higgs boson resonance
observed at the LHC. 
In the $Z^\prime$ model the Higgs representations are
chiral under the additional $U(1)_{Z^\prime}$ gauge
symmetry, and the $\mu$--term is produced by its breaking.

While the associated massive $Z^\prime$ vector boson, is well motivated,
it is not guaranteed to exist within reach of planned collider experiments.
It is not reasonable to design an experiment with no guarantee of
delivering substantial gain in our basic understanding of nature,
in the form of improved measurements of the prevailing theory,
but solely to hinge it on restricting the parameter space
of a rather hypothetical theoretical speculation.
On the other hand, the possibility of making substantial
new discoveries mandates explorations of new energy frontiers.
The FCC@50TEV is set to achieve both objectives.
It will test the most important unexplored sector
of the Standard Model and will probe new physics at
new energy scales.

The requirement that the chiral spectrum in the string
derived $Z^\prime$ model is free of anomalies
mandates the existence of additional matter states
beyond the Standard Model. The extra matter states
obtain mass terms by the spontaneous breaking
of the extra $U(1)_{Z^\prime}$ symmetry. Thus, if the $U(1)_{Z^\prime}$
symmetry is unbroken down to low scales, the extra matter
states may be within reach of the LHC, or forthcoming
collider experiments. The string inspired spectrum is
shown in the table \ref{table27rot}

\begin{table}[!h]
\noindent 
{\small
\begin{center}
{
\begin{tabular}{|l|cc|c|c|c|}
\hline
Field &$\hphantom{\times}SU(3)_C$&$\times SU(2)_L $
&${U(1)}_{Y}$&${U(1)}_{Z^\prime}$  \\
\hline
$Q_L^i$&    $3$       &  $2$ &  $+\frac{1}{6}$   & $-\frac{2}{5}$   ~~  \\
$u_L^i$&    ${\bar3}$ &  $1$ &  $-\frac{2}{3}$   & $-\frac{2}{5}$   ~~  \\
$d_L^i$&    ${\bar3}$ &  $1$ &  $+\frac{1}{3}$   & $-\frac{4}{5}$  ~~  \\
$e_L^i$&    $1$       &  $1$ &  $+1          $   & $-\frac{2}{5}$  ~~  \\
$L_L^i$&    $1$       &  $2$ &  $-\frac{1}{2}$   & $-\frac{4}{5}$  ~~  \\
%
\hline
$D^i$       & $3$     & $1$ & $-\frac{1}{3}$     & $+\frac{4}{5}$  ~~    \\
${\bar D}^i$& ${\bar3}$ & $1$ &  $+\frac{1}{3}$  &   $+\frac{6}{5}$  ~~    \\
$H^i$       & $1$       & $2$ &  $-\frac{1}{2}$   &  $+\frac{6}{5}$ ~~    \\
${\bar H}^i$& $1$       & $2$ &  $+\frac{1}{2}$   &   $+\frac{4}{5}$   ~~  \\
\hline
$S^i$       & $1$       & $1$ &  ~~$0$  &  $-2$       ~~   \\
\hline
\hline
$h$         & $1$       & $2$ &  $-\frac{1}{2}$  &  $-\frac{4}{5}$  ~~    \\
${\bar h}$  & $1$       & $2$ &  $+\frac{1}{2}$  &  $+\frac{4}{5}$  ~~    \\
%
%
%
\hline
$\phi$       & $1$       & $1$ &  ~~$0$         & $-1$     ~~   \\
$\bar\phi$       & $1$       & $1$ &  ~~$0$     & $+1$     ~~   \\
\hline
\hline
$\zeta^i$       & $1$       & $1$ &  ~~$0$  &  ~~$0$       ~~   \\
\hline
\end{tabular}}
\end{center}
}
\caption{\label{table27rot}
Supermultiplet spectrum and
$SU(3)_C\times SU(2)_L\times U(1)_{Y}\times U(1)_{{Z}^\prime}$
quantum numbers, with $i=1,2,3$ for the three light
generations. The charges are displayed in the
normalisation used in free fermionic
heterotic--string models. }
\end{table}

\begin{figure} 
\begin{center}
\includegraphics[width=7.cm]{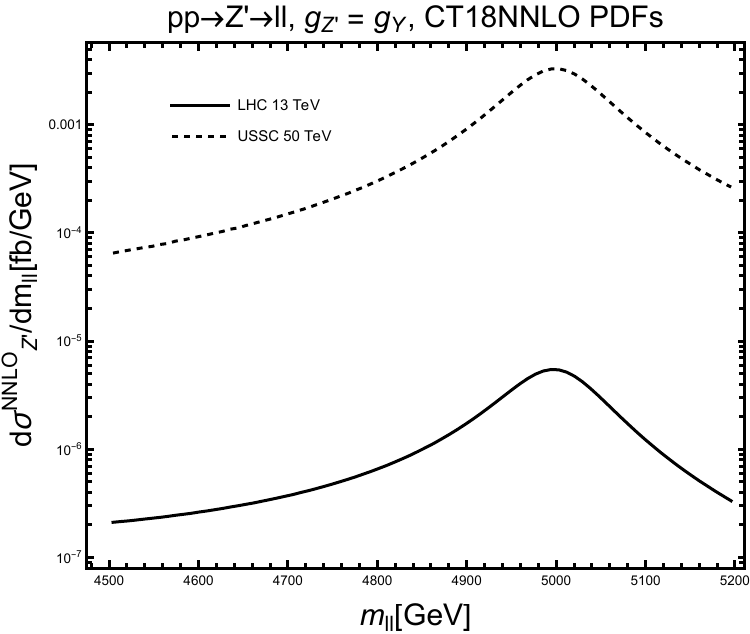}
\caption{$Z^\prime$ production and leptonic decay at 14TeV and 50TeV
(figure taken from arXiv:2309.15707 \cite{McFG}) }
\label{zpatpp}
\end{center}
\end{figure}

\noindent
Inspired from the string derived
model we can explore the possible signatures in contemporary 
collider experiments \cite{zppheno, McFG, wdm, fg1}. These
include the effect of the extra matter states on electroweak
observables \cite{McFG, fg1} and possible existence of light
sterile neutrinos. The FCC@50TeV will be particularly
instrumental in studying extra $Z^\prime$ models. Figure
\ref{zpatpp} shows the production cross section and leptonic decay
of the string derived $Z^\prime$ vector boson at 14TeV and 50TeV,
and demonstrates an increase by $\sim$ three order of magnitude
by going from LHC@14TeV to FCC@50TeV. We expect this increase to
be across the board for many processes that are weak or TeV scale
suppressed as {\it e.g.} is the case for a putative $Z^\prime$ vector
boson. 

As another example of string derived signatures of
physics Beyond the Standard Model, we can consider
dark matter candidates in string models.
Many phenomenological string constructions possess
$N=1$ spacetime supersymmetry, which is broken at
intermediate or low scale. These models give rise
to dark matter candidates that typically are
discussed in supersymmetric extensions of the Standard
Model, {\it e.g.} the Lightest Supersymmetric Particle (LSP)
in the Minimal Supersymmetric Standard Model (MSSM).
Stability of the LSP requires the existence of
$R$--parity, which is a global symmetry, and might not be
respected in string constructions. The heterotic--string
models that maintain the $SO(10)$ embedding
of the Standard Model spectrum give rise
to an additional $U(1)$ symmetry which is embedded
in $SO(10)$ and has to be broken to generate small
neutrino masses. In the free fermionic models this
is given by the combination
$$U(1)= U(1)_C-U(1)_L.$$
The available scalar states in the massless string spectrum
necessitate that lepton number is broken by one unit in
string models and hence that $R$--parity is broken.
Unbroken $R$--parity requires that lepton number
is broken by two units, which can be obtained
by using the VEV of the 126 representation of
$SO(10)$ or the component in the 126 that has
lepton number equal to 2. The caveat is that
it has been argued that the 126 cannot be obtained
in perturbative heterotic--string constructions
\cite{DMR}, and it is doubtful whether it can be realised 
in non--perturbative extensions of string theory, {\it e.g.}
in $F$--theory. These string constraints indicate that
the LSP is unlikely to be a viable dark matter candidate in
heterotic--string vacua.

String models give rise to several other dark matter candidates.
The first kind are hidden sector glueballs \cite{hidsecglu}.
The hidden sector of quasi--realistic heterotic--string constructions
gives rise in general to non--Abelian gauge group factors
\cite{BDFaxions}, and cannot be broken solely to Abelian
group factors. This should be regarded as an empirical observations
and not as a mathematical proof. In ref. \cite{BDFaxions}
a classification was performed of the hidden gauge group factors
in the Standard--like Models. The hidden gauge group correspond to the
group factors that arise from the set of $\{{\bar\phi}^{1, \cdots, 8}\}$
right--moving complex worldsheet fermions, {\it i.e.} the Standard Model
states are not charged under these group factors. This can be contrasted
with the flavour symmetries that arise from the
$\{y,\omega\vert {\bar y}, {\bar\omega}\}^{1, \cdots, 6}$ worldsheet
fermions that are reduced to utmost $U(1)$ symmetries.
The free fermionic models also give rise to matter states in vector--like
representations that are charged under the hidden gauge group factors.
This is a generic feature of the fermionic $Z_2\times Z_2$ orbifolds
and can be traced to the breaking at the string level of the
worldsheet supersymmetry from
$(2,2)\rightarrow (2,0)$,
or to the breaking of $E_6\times U(1)^2$ to
$SO(10)\times U(1)^3$. Given that these
matter states are in vector--like representations, and are not chiral
they generically get mass terms at the cubic level or higher order terms
in the superpotential. Thus, at low scale only the vector bosons of
the hidden--sector group factors will remain massless. These hidden sector
group factors can be Abelian or non--Abelian and whether any of them remain
unbroken below the string scale is subject to the imposition of
further phenomenological criteria, like viable fermion mass matrices,
{\it etc}. The non--Abelian group factors can condense at some intermediate
energy scale, potentially producing viable hidden glueball dark matter
\cite{hidsecglu, othersglu}. Abelian hidden dark photons have also been
of substantial interest in the BSM community \cite{darkphorev}.

Another distinct class of dark matter candidates are the so--called
``Wilsonian Dark Matter'' candidates. This is a general class
of states that arise generically in string models
due to the Wilson line breaking of the non--Abelian
gauge interactions \cite{WW, bert, fc, ccf, wdm}.
Their origin is clearly seen in
the quasi--realistic free fermionic models.
The models contain sectors that preserve the underlying $SO(10)$
GUT symmetry and those that break it. In the NAHE--set based models
the basis vectors that preserve the $SO(10)$ symmetry
are the NAHE--set
basis vectors, whereas the basis vectors that extend the NAHE--set,
typically denoted by Greek letters, break the $SO(10)$ symmetry.
The sectors that contain an odd combination of $SO(10)$ breaking
vector will give rise to exotic Wilsonian states. The terminology
``Wilsonian states'' is borrowed from the corresponding orbifold
construction \cite{WW}, in which the exotic states arise due to the
Wilson--line breaking of the non--Abelian gauge symmetry with a remnant
unbroken $U(1)$ symmetry. In the string constructions the Wilson--line
breaking give rise to physical states in the string
spectrum that do not satisfy the quantisation conditions
of the original unbroken $SO(10)$ symmetry. This is a unique
stringy phenomena. 
In the classification basis models, the basis vectors
$\{{\bf 1}, S, b_i,~e_i, ~z_i\}$ do not break the $SO(10)$
symmetry. The basis vectors denoted by Greek letters
do break the $SO(10)$ symmetry, and the distinction between
$SO(10)$ preserving sectors and $SO(10)$ breaking vectors
is the same in these models. 

The construction of quasi--realistic free fermionic models, in either 
the NAHE--based models, or the systematic 
classification method, can be seen
in two stages. The first 
consists of the basis vectors that 
respect the $SO(10)$ gauge symmetry.
The models at this level produce 
spinorial and vectorial multiplets of $SO(10)$.
The second consists of the inclusion of basis
vectors that break the $SO(10)$ gauge
symmetry to one of its a subgroups. 

Consequently, the sectors in a heterotic--string model
can be divided into those that break the $SO(10)$ symmetry
and those that do not. States that are obtained
from sectors that respect the $SO(10)$ symmetry correspond 
to Standard Model states, or are Standard Model singlets.
Sectors that break the $SO(10)$ symmetry give rise to exotic
states, {\it i.e.} states that carry fractional charge 
under $U(1)_{\rm e.m.}$ or under $U(1)_{Z^\prime}\in SO(10)$. 
The exotic states are classified 
by the $SO(10)$ symmetry breaking
pattern in the sector from which they arise.

The Cartan subalgebra of the observable gauge symmetry in
the free fermionic heterotic--string 
models arises from the complex worldsheet 
fermions $\{{\bar\psi}^{1,\cdots,5}, {\bar\eta}^{1,2,3}\}$, 
with ${\bar\psi}^{1,\cdots,5}$ generating the Cartan
generators of $SO(10)$ and its subgroups.
The complex worldsheet fermions
${\bar\eta}^{1,2,3}$ give rise to three $U(1)$ symmetries.
The $SO(10)$ gauge group is reduced to 
one of its subgroups with the following assignments:
\beqn
&1.&b\{{{\bar\psi}_{1\over2}^{1\cdots5}}\}=
\{{1\over2}{1\over2}{1\over2}{1\over2}
        {1\over2}\}\Rightarrow SU(5)\times U(1),\label{su51breakingbc}\\
&2.&b\{{{\bar\psi}_{1\over2}^{1\cdots5}}\}=\{1~ 1\, 1\, 0\, 0\}\,
  \Rightarrow SO(6)\times SO(4).
\label{so64breakingbc}
\eeqn
To reduce the $SO(10)$ symmetry to
$SU(3)_C\times SU(2)_L\times
U(1)_C\times U(1)_L$ \cite{fny, mshsm}
both steps, 1 and 2, are used, in two separate basis
vectors\footnote{$U(1)_C={3\over2}U(1)_{B-L};
U(1)_L=2U(1)_{T_{3_R}}.$}.
The breaking pattern
$SO(10)\rightarrow SU(3)_C\times SU(2)_L\times SU(2)_R \times U(1)_{B-L}$
\cite{lrs} is obtained with: 
\beqn
&3.&b\{{{\bar\psi}_{1\over2}^{1\cdots5}}\}=
\{{1\over2}{1\over2}{1\over2}00\}\Rightarrow SU(3)_C\times U(1)_C
\times SU(2)_L\times SU(2)_R,
\label{su3122breakingbc}
\eeqn
and the breaking pattern
$SO(10)\rightarrow SU(4)_C\times SU(2)_L\times U(1)_R$ \cite{su421}
results from: 
\beqn
&4.& b\{{{\bar\psi}_{1\over2}^{1\cdots5}}\}=
\{000{1\over2}{1\over2}\}\Rightarrow SU(4)_C\times
SU(2)_L\times U(1)_R.
\label{su421breakingbc}
\eeqn
It was shown
that the breaking pattern
(\ref{su421breakingbc})
does not produce viable models \cite{su421}.

The matter states that carry exotic charges with respect
to the $SO(10)$ gauge group are
classified according to the $SO(10)$ symmetry
breaking pattern in the sectors from which they are obtained. 
A combination of basis vectors that produces exotic states
contains in it the $SO(10)$ breaking basis vectors. 
The standard--like models 
contain both of the assignments shown in (\ref{su51breakingbc})
and in (\ref{so64breakingbc}) and consequently contain
the exotic states that arise in the flipped $SU(5)$
and the $SO(6)\times SO(4)$ models, 
as well as those that arise solely in the Standard--like models. 
The notation 
\begin{equation}
[(SU(3)_C\times U(1)_C);
     (SU(2)_L\times U(1)_L)]_{(Q_Y,Q_{Z^\prime},Q_{\rm e.m.})},
\label{notation}
\end{equation}
is used to denote the charges of the states that arise
in the exotic sectors, 
where $U(1)_C$ and $U(1)_L$ are defined in terms of the 
worldsheet charges by
\beq
Q_C=Q({\bar\psi}^1)+Q({\bar\psi}^2)+ Q({\bar\psi}^3)~
{\rm and } ~
Q_L=Q({\bar\psi}^4)+Q({\bar\psi}^5).
\label{qcql}
\eeq
The  $SU(5)\times U(1)_{\tilde 5}$ combinations are given by
\beqn
U(1)_5 & =  & \frac{1}{3}U(1)_C ~-~ \frac{1}{2} U(1)_L ~~\in~~ SU(5)\\
~~~ 
U(1)_{\tilde 5} & = & ~~U(1)_C ~+~  ~~U(1)_L ~~\notin~~ SU(5)
\eeqn
whereas the weak hypercharge and ${Z^\prime}$ charges in eq. 
(\ref{notation}) are given by
\beqn
U(1)_Y & =  & \frac{1}{3}U(1)_C ~+~ \frac{1}{2} U(1)_L ~~=~~ 
                \frac{2}{5}U(1)_5 ~-~\frac{1}{5}U(1)_{\tilde 5}
\label{u1y}
\\
~~~ 
U(1)_{Z^\prime} & = & ~~U(1)_C ~-~  ~~U(1)_L ~~=~~
                \frac{12}{5}U(1)_5 ~+~\frac{1}{5}U(1)_{\tilde 5}  .
\label{u1zprime}       
\eeqn
$U(1)_C$ and $U(1)_L$ are similarly defined in the Pati--Salam models.
The electromagnetic charge is given by
\beq
U(1)_{\rm e.m.} ~=~ T_{3_L}~+~ U(1)_Y .
\eeq
Employing the notation of eq. (\ref{notation})
the charges of the Standard Model states are
\beqn
{e_L^c}&\equiv& ~~[(1,{3\over2});(1,1)]_{(1,1/2,1)};\label{elc}\\
{u_L^c}&\equiv& ~~[({\bar 3},-{1\over2});(1,-1)]_{(-2/3,1/2,-2/3)};
							\label{ulc}\\
Q&\equiv& ~~[(3,{1\over2});(2,0)]_{(1/6,1/2,(2/3,-1/3))};\label{q}\\
{N_L^c}&\equiv& ~~[(1,{3\over2});(1,-1)]_{(0,5/2,0)};\label{nlc}\\
{d_L^c}&\equiv& ~~[({\bar 3},-{1\over2});(1,1)]_{(1/3,-3/2,1/3)};
							\label{dlc}\\
L&\equiv& ~~[(1,-{3\over2});(2,0)]_{(-1/2,-3/2,(0,1))},\label{l}
\eeqn
and arise  from spinorial 16 representations of $SO(10)$, {\it i.e.}
from sectors that preserve the $SO(10)$ gauge group.
The light Higgs electroweak doublets similarly  arise from $SO(10)$ 
vectorial representations. The exotic states are obtained from sectors
that break the $SO(10)$ gauge group and are classified by the 
$SO(10)$ symmetry breaking pattern in each sector. 
Sectors that reduce the $SO(10)$ symmetry to the flipped
$SU(5)$ subgroup produce the assignment in eq.
(\ref{su51breakingbc}) and generate the states
\beqn
& &[(3,-{1\over4});(1,~~{1\over2})]_{(1/6,-3/4,1/6)}~~~~;~~~~
  [(\bar3,~~{1\over4});(1,-{1\over2})]_{(-1/6,~~3/4,-1/6)},
\label{fsu5etrip} \\
& &[(1,~~{3\over4});(2,-{1\over2})]_{(~0~,5/4,\pm1/2)}~~~~;~~~~
  [(1,-{3\over4});(2,~~{1\over2})]_{(~~~0~,-5/4,\pm1/2)},
\label{fsu5edoub} \\
& &[(1,~~{3\over4});(1,~~{1\over2})]_{(1/2,1/4,~~1/2)}~~~~;~~~~
  [(1,-{3\over4});(1,-{1\over2})]_{(-1/2,-1/4,-1/2)}. 
\label{fsu5esing}
\eeqn
Sectors that reduce the $SO(10)$ symmetry to the $SO(6)\times SO(4)$
subgroup contain the assignment in eq.
(\ref{so64breakingbc}) and generate the states
\beqn
& &[(3,~~{1\over2});(1,~{~0})]_{(1/6,~~1/2,~~1/6)}~~~~;~~~~
  [(\bar3,-{1\over2});(1,~{~0})]_{(-1/6,-1/2,-1/6)},
\label{so64etrip} \\
& &[(1,~~{3\over2});(1,~{~0})]_{(1/2,~~3/2,~~1/2)}~~~~;~~~~
  [(1,-{3\over2});(1,~~{~0})]_{(-1/2,-3/2,-1/2)},
\label{so64esing1} \\
& &[(1,~{~0});(1,~~{~1})]_{(1/2,~~-1,~~1/2)}~~~~;~~~~
   [(1,~{~0});(1,~-{ 1})]_{(-1/2,~~1~,-1/2)},
\label{so64esing2}\\
& &[(1,~{~0});(2,~~{~0})]_{(~~0,~~~0,~\pm1/2)}~~~~.
\label{so64edoub}
\eeqn
Sectors that reduce the $SO(10)$ symmetry to the Standard--like Model
subgroup include 
a linear combination of the assignments in eq.(\ref{su51breakingbc})
and eq. (\ref{so64breakingbc}). These sectors generate states that carry 
standard charges with respect to the Standard Model gauge symmetry
but possess fractional non--GUT charges under the $U(1)_{Z^\prime}$ 
combination in eq. (\ref{u1zprime}): 
\beqn
& &[(3,-{1\over4});(1,-{1\over2})]_{(-1/3,~~1/4,-1/3)}~~~~;~~~~
   [(\bar3,~~{1\over4});(1,~~{1\over2})]_{(~~1/3,-1/4,~~1/3)},
\label{slmetrip} \\
& &[(1,~~{3\over4});(2,-{1\over2})]_{(~~1/2,~~3/4,~(1,0))}~~~~;~~~~
  [(1,-{3\over4});(2,~~{1\over2})]_{(-1/2,-3/4,(0,-1))},~~
\label{slmedoub} \\
& &[(1,~~{3\over4});(1, -{1\over2})]_{(~~~0~,~~5/4,~~~0~)}~~~~;~~~~
  [(1,-{3\over4});(1,-{1\over2})]_{(~~~0,-5/4,~~~0)}. 
\label{slmesing}
\eeqn

The exotic states appearing in eqs. 
(\ref{slmetrip},\ref{slmedoub}, \ref{slmesing})
may give rise to viable dark matter candidates, provided that
the heavy Higgs states that break $U(1)_{Z^\prime}$
carry standard GUT charges with respect to $U(1)_{Z^\prime}$. 
In this case a remnant discrete symmetry forbids the formation of
unsuppressed terms that can lead to decay of the exotic states to 
the Standard Model states \cite{ccf, wdm}.
The type of dark matter states that are generated depend on
whether on the scale of $U(1)_{Z^\prime}$ breaking and whether
inflation is assumed. To illustrate the possible scenarios in detail,
I consider the string derived $Z^\prime$ model of ref. \cite{frzprime}.

Table (\ref{table27rot}) shows the Standard Model state that are
obtained in the string derived $Z^\prime$ model from the
27 representation of $E_6$ as well as the exotic Wilsonian type states.
Inspecting the states in table (\ref{table27rot}) we note the existence
of a Standard Model singlet $S^i$ with $Q_{Z^\prime}=-2$. This state is obtained
from the 27 representation of $E_6$. On the other hand, we note the
states $\phi$ and $\bar\phi$ which are Standard Model singlets with
charge $Q_{Z^\prime}=\mp1$. These states are Wilsonian type states
and arise due to the breaking of the $E_6$ symmetry by Wilson lines
in the string models. 

Several cases to consider are listed below: 
\begin{enumerate}
\item $M\gg M_{Z^\prime}$ without inflation~~~~~~~~~{$\Rightarrow M\le 10^{5}~\hbox{GeV}$}
\item { $M\gg M_{Z^\prime}$ with inflation and $T_R > M_{Z^\prime}$~~~~~
{$\Rightarrow M > T_R\left[25+{{1}\over{2}}\ln\left({{M}\over{T_R}}\right)\right].$}}
\item  { $M\ll M_{Z^\prime}$ without inflation ~~~~~~~
{$\Rightarrow M<3~\hbox{keV}$}}
\item { $M\ll M_{Z^\prime} ~~\hbox{with inflation}~~
M~~
\begin{cases}
>~T_R\left[25+{{1}\over{2}}\ln\left({{M^5}\over{M_{Z^\prime}^4T_R}}\right)\right]~,
                 &   T_R < M \cr%
<~{{M^4_{Z^\prime}\over{T_R^3}}6.9\times 10^{-25}%
\left({{g_*}\over{200}}\right)^{1.5}%
{{1}\over{N_{Z^\prime} g^2_{\rm eff}}}},& T_R > M
\end{cases}
$}
\end{enumerate}
where $M_{Z^\prime}$ is the mass of the $Z^\prime$
vector boson and $M$ is the dark matter mass.
We can consider scenarios with $M< M_{Z^\prime}$ or $M> M_{Z^\prime}$.
In case $M\gg M_{Z^\prime}$ without inflation,
the Wilsonian Dark Matter (WDM) is constrained
to be below $10^{5}$GeV as it is in thermal equilibrium 
in the early universe. 
In the case $M>M_{Z^\prime}$ with inflation, the WDM
is diluted by inflation and is reproduced by reheating to the required 
phenomenological abundance, which yields a relation between the
WDM mass and the reheating temperature. In this case the WDM
can be superheavy \cite{ccf, wdm}.
In case $M<M_{Z^\prime}$ without inflation, the WDM behaves 
like warm dark matter and is constrained to be below 3 keV.
Finally, in case $M<M_{Z^\prime}$ with inflation,
there is a relation between $M,~M_{Z^\prime}$ and the
reheating temperature $T_R$.

Of all the stable string relic candidates, the Standard Model singlet
fields, as in the concrete example of the Wilsonian Dark Matter
candidates in the string derived $Z^\prime$ model, serves as the
one which is least constrained from an observational point of view.
However, perhaps the most interesting are the exotic states with
fractional $\pm1/2$ electric charge. These states are severely
constrained by observations and must be sufficiently diluted
and/or sufficiently massive to avoid conflict with the data.
Nevertheless, this class of states is endemic in all the free
fermionic models constructed to date and serve as their generic
signature. We note that while observation of a composite
Higgs state will nullify the relevance of this class
of perturbative string compactifications, observation
of states with fractional $\pm1/2$ electric charge will
provide strong evidence in their favour. It should be
noted, however, that they can be confined to the massive string
spectrum, rather than exist as massless states in the
string vacua with some intermediate mass value \cite{exophobic}. 

It is noted that the string constructions give rise to a variety of
dark matter candidate that can be explored experimentally. Furthermore,
The properties of the string vacua constrain the allowed
possibilities and serve as guides for these searches.
As a final example, I turn to the case of the QCD axion.

The axion solution to the strong CP problem in string theory
has been of substantial interest over the years
\cite{KimChoi1985, SW2006, Gendler2025} but received little attention in the
quasi--realistic free fermionic models. In ref. \cite{LNSCP} the
question was studied in the ``Revamped'' flipped $SU(5)$
model of ref. \cite{revamped} and in ref. \cite{Halyo1993}
in the Standard--like Model of ref. \cite{plb278}.
The two papers observed that string derived models contain
states that can play the role of a QCD axion but that the
conditions are not fulfilled for them to be viable phenomenologically.
The axion fields fall into three categories: 1. the model independent
axion which arises as the pseudoscalar dual of the
four--dimensional antisymmetric tensor field $B_{\mu \nu}$; 2. an
axion--like field that arises from the existence
of an anomalous $U(1)$ symmetry in the string derived models; 3.
additional global $U(1)$ symmetries that are obtained from the
left--moving sector of the heterotic--string. A strict constraint
on the  axion field to provide a viable solution to the
strong CP problem is that its decay constant $f_a$
falls in the narrow window \cite{PDG2020}
\begin{equation}
    10^{10}\,\mathrm{GeV}
    \lesssim
    f_a
    \lesssim
    10^{12}\,\mathrm{GeV}.
    \label{axiondecayconstant}
\end{equation}
It is remarked that this bound is not universal. Axion fields
with decay constants near the string scale may remain viable for suitable
initial conditions or cosmological scenarios.
Recent studies investigated this possibility in string--theory
\cite{Reig2025, Reig2026},
although their cosmological viability depends on specific
assumptions of inflation and axion production.
Respecting the conservative bound (\ref{axiondecayconstant})
we recently performed a more thorough investigation of
axion fields in free fermionic Standard--like Models.
An important feature in this regard is the possible
hidden sector gauge groups that may arise in free fermionic models.
The hidden sector gauge symmetry can be generated in free fermionic models
from different sectors. The Neveu--Schwarz (NS) sector produces the generators
of the Cartan sub--Algebra. Additional vector bosons from the NS--sector
typically enhance the Cartan generators to $SO(2n)$ or $SU(n)\times U(1)$
gauge symmetries. Any vector bosons arising from additional sectors
enhance the gauge symmetry from the NS--sector, {\it e.g.}
the sector $\zeta_1={\bf 1}+b_1+b_2+b_3$ of the NAHE--set enhance
the $SO(16)$ gauge symmetry arising from the NS sector to $E_8$.
The quasi--realistic free fermionic models typically contain
numerous additional sectors that may enhance the observable and
hidden sector gauge symmetries. Vacua with enhancement of observable
gauge symmetries are rejected and enhancements of the hidden
sector may be retained.

The axion solution to the strong CP problem is obtained
by the spontaneous breaking of a global $U(1)_A$ symmetry,
with a mixed anomalous diagram $SU3)_C^2\times U(1)_A$.
The caveat is that $U(1)_A$ may have anomalous diagrams
with the hidden sector non--Abelian group factors. If
these non--Abelian gauge symmetries confine at a scale which
is far above the QCD scale, the axion decay constant
will be outside the allowed region in (\ref{axiondecayconstant}).
The confinement scale of these hidden sector factors
depend on the vector boson content of the gauge symmetry.
For larger gauge symmetries the confinement scale
will be too high. This is the reason that
\cite{LNSCP} and \cite{Halyo1993} found that
the axion solution is not viable in quasi--realistic
free fermionic models. Thus, the key is to
investigate the possible hidden sector gauge
symmetries that may arise in the free fermionic
models. Given that the Standard--like Model
contain two $SO(10)$ breaking basis vectors
and that these basis vectors also reduce the
hidden sector gauge symmetry, the Standard--like Models
are the most amenable to accommodating a viable axion
solution to the strong CP problem. This analysis
was undertaken in \cite{BDFaxions}. It was found that
the hidden sector gauge symmetry may at most reduce
to $SU(2)^n\times U(1)^{8-n}$ and the conditions for
producing a viable axion solution to the strong CP problem
were identified.

\section{Experimental priorities and future facilities}

There is a misconception in particle physics that the
task of an experiment is to discover new physics. I
would like to challenge this conception. The task
of a particle physics experiment is to improve the
measurements of the parameters underlying the
Standard Model. If an experiment is able to
constrain the error bars on the measurement
of the Standard Model parameters then it should be deemed
to have been successful. Discovery of new physics
can come about from failure of established
theoretical paradigm to provide viable
parameterisation of the experimental data.
Discovery of new physics can come about also
from observation of new particle resonances and/or
new symmetry principles and/or their violation.
Positing experiments on the discovery
of a new speculative theoretical paradigm
needs to be sufficiently well grounded
in the already established foundations to
warrant serious consideration. In this context,
we may be reminded of Pauli's aversion to
the introduction of a new particle to salvage the
principle of energy conservation \cite{Pauli1978}. 
Nevertheless, the objective of scientific exploration is
to explore new frontiers and seek new knowledge.
It is imperative for this purpose to develop the
instruments used in such explorations.

The future of the experimental particle physics program has
been under scrutiny over the past few years.
While the string vacua are able to produce the gross
structure of the Standard Model and give rise to
numerous scenarios Beyond the Standard Model,
it is clear that at present the electroweak symmetry
breaking mechanism with the Higgs particle at
its centre is the highest priority. Elucidating
this sector of the Standard Model is the new frontier and presents
numerous experimental and theoretical challenges, including its
self--coupling, discussed in section \ref{triplehiggscoupling},
and its couplings to the lighter fermions. For this reason
we have been advocating over the past few years the
construction of an Upgraded Superconducting Super Collider
\cite{SZpUSSC, Understanding, DFGG, ForC}.
The basic premise of the proposal is an FCC--hh collider
in  90--100km ring,
with magnets that utilise existing {\bf NbTi} superconducting
alloy technology. The current LHC magnets that use the same
technology operate at 8.3Tesla, and it may be possible to
construct magnets with up to $\sim10$Tesla magnetic fields.
The parameters of this proposal are similar to the defunct
Superconducting Super Collider (SSC) that was supposed to
operate with 6.3Tesla magnets in a 87.1km ring and deliver
two 20TeV colliding beams, {\it i.e.}
40TeV Centre of Mass (CoM) energy. An Upgraded SSC (USSC)
can therefore be envisioned with 50TeV CoM energy.
It may also be viewed as FCCLHC, {\it i.e.} as an
FCC Hadron collider with LHC magnet technology, or
as FCC@50TeV, {\it i.e.} an FCC--hh collider, but not
at the 100TeV envisioned in CERN's FCC program, but at
50TeV. CERN's FCC program envisions an initial FCC--ee
phase and a subsequent FCC--hh phase that utilises
the ${\bf {\rm Nb}_3{\rm Sn}}$ superconducting alloys that
will enable 14--16Tesla magnets. This magnet technology is yet
to be developed. We may be reminded of the enormity of the
challenge in the design a successful collider experiment
\cite{tunnelvisions}, and the magnet design is the decisive
factor in the enterprise. The project requires a robust
design that can be produced on industrial scale for a $\sim90$km
ring and deliver a stable magnetic field over a period of
$\sim30$ years. The cost is another factor that should  be
considered. At present the ${\bf {\rm Nb}_3{\rm Sn}}$
magnets are about a factor of six more expensive compared
with {\bf NbTi} magnets. Given that the {\bf NbTi} magnet
technology is off--the--shelf technology and the Original
SSC timeline, the USSC/FCCLHC/FCC@50TeV can become operational
in 10 years from decision, {\it i.e.} it can run in parallel
to CERN's FCC--ee and contribute to elucidating the parameters
of the Higgs sector and the electroweak symmetry breaking mechanism.
Additionally, the FCC@50TeV will have a fair shot at BSM physics,
provided that it exists in the $\sim5$TeV range. 
The capacity of the FCC@50TeV to measure the Higgs triple coupling was
illustrated in section \ref{triplehiggscoupling}.

\section{Conclusions}

String theory provides the arena to study the synthesis of
the Standard Model with gravity. For this purpose, phenomenological three
generation string GUT models were constructed in the free fermionic
formulation. The models in this class share a common structure and
correspond to $Z_2\times Z_2$ toroidal orbifold compactifications
\cite{z2z2corr, panos}.
The free fermionic heterotic string models represent one class and
other classes have been studied in the literature over the years
\cite{others}. A common prediction of perturbative heterotic string
constructions is that the Standard Model Higgs boson is a fundamental
scalar state in the physical spectrum. Future Collider Facilities
will shed light on the nature of the Higgs boson and of immediate
experimental interest is the measurement of the triple Higgs coupling
that will shed light on the nature of the Higgs potential and
electroweak symmetry breaking. A comparative study of the
triple Higgs measurements at the lepton collider FCC@350GeV versus
the hadron collider FCC@50TeV was illustrated in section
\ref{triplehiggscoupling}. Whereas the FCC@350GeV will provide an
unprecedented measurement of the electroweak parameters, the FCC@50TeV
will measure the triple Higgs coupling to 6\% accuracy.
It will provide a much needed intermediate step between the
LHC@14TeV and CERN's FCC@100TeV. The mantle can be readily taken on
by the US or China, given that the technology is off--the--shelf
technology, and at a cost of \$20B can be funded by the wealthiest
individuals among them, at the prize of enormous potential
economic benefit in industrial magnet technology. Alternatively,
we proposed \cite{SZpUSSC, Understanding, DFGG, ForC}
that it can be taken on by new players into the field
at the additional prize of new scientific accolades and discoveries.
The phenomenological string models provide a guide for Beyond
the Standard Model scenarios that range from additional matter and
gauge symmetries that may appear in future colliders to exotic
dark matter states and hidden sectors.  


\end{paracol}

\bigskip

{\bf Acknowledgements}

\noindent
I would to that Eman Basaad, Luke Detraux, Mark Goodsell, Marco Guzzi and
Farid Ibrahimov for collaboration and discussions. 
Section  \ref{triplehiggscoupling} was produced with Claude Opus 5.5. 
This work is supported in part by the STFC Consolidated Grant ST/X000699/1. 

\reftitle{References}

\end{document}